\documentclass{article}

\usepackage{arxiv}
\renewcommand{\headeright}{}
\renewcommand{\undertitle}{}
\usepackage[utf8]{inputenc}
\usepackage[T1]{fontenc}
\usepackage{hyperref}
\usepackage{url}
\usepackage{booktabs}
\usepackage{amsfonts}
\usepackage{nicefrac}
\usepackage{microtype}
\usepackage{graphicx}
\usepackage[numbers,sort&compress]{natbib}
\usepackage{doi}
\usepackage{hyperref}
\usepackage{amssymb}
\usepackage{bm}
\usepackage{booktabs}
\usepackage{array}
\usepackage{algpseudocode}
\usepackage[caption=false]{subfig}
\makeatletter
\providecommand*{\toclevel@algorithm}{2}
\makeatother
\usepackage{placeins}
\usepackage[export]{adjustbox}
\usepackage{tikz}
\usetikzlibrary{arrows.meta,fit,backgrounds,calc}
\usepackage{amsmath}
\usepackage{bm}
\usepackage{algorithm}
\newcommand{\design}{\xi}
\newcommand{\param}{\theta}
\newcommand{\Param}{\Theta}
\newcommand{\pdf}{p}
\newcommand{\cdf}{P}
\newcommand{\EE}{\mathbb{E}}
\newcommand{\RR}{\mathbb{R}}

\newcommand{\DKL}{D_{\mathrm{KL}}}
\newcommand{\learnnoise}{\mathcal{E}_{\mathrm{l}}}
\newcommand{\valnoise}{\mathcal{E}_{\mathrm{v}}}
\newcommand{\pref}{\pdf_{\mathrm{ref}}}

\newcommand{\Normal}{\mathcal{N}}

\DeclareMathOperator*{\argmax}{argmax}

\newcommand{\paramset}{\bm{\Theta}}
\newcommand{\designset}{\Xi}
\usepackage{amsthm}
\theoremstyle{remark}
\newtheorem{remark}{Remark}
\newtheorem{proposition}{Proposition}
\theoremstyle{remark}
\newcolumntype{L}[1]{>{\raggedright\arraybackslash}p{#1}}

\title{Bayesian Goal-Oriented Optimal Experimental Design\\
for Reducing Uncertainty in Model Validation}

\author{
  Codie Fiedler Kawaguchi
  \thanks{Mechanical Engineering, University of Michigan
    (\texttt{cfkawa@umich.edu}).}
  \And
  Caleb Dahlke
  \thanks{Aerospace Engineering, University of Michigan
    (\texttt{cdahlke@umich.edu}).}
  \And
  Eric Johnsen
  \thanks{Mechanical Engineering, University of Michigan
    (\texttt{ejohnsen@umich.edu}).}
  \And
  Xun Huan
  \thanks{Mechanical Engineering, University of Michigan
    (\texttt{xhuan@umich.edu}).}
}

\hypersetup{
  pdftitle={Bayesian Goal-Oriented Optimal Experimental Design
    for Reducing Uncertainty in Model Validation},
  pdfauthor={Codie Fiedler Kawaguchi, Caleb Dahlke, Eric Johnsen, Xun Huan},
  bookmarksdepth=2
}

\date{}

\begin{document}

\maketitle

\begin{abstract}
Validation assesses whether a computational model adequately represents a
physical system by comparing its predictions with observations from a
validation experiment. When the model parameters are uncertain, so is this
assessment. We use Bayesian goal-oriented optimal experimental design to select
a separate \emph{learning experiment} whose data best reduce this uncertainty.
The quantity of interest (QoI) is a user-chosen discrepancy between the model's
predicted distribution of the validation data and a reference distribution
constructed from these data. The
learning design maximizes the expected information gain (EIG) in this QoI. If
the validation experiment has been performed, the EIG uses the resulting
reference. Otherwise, it is averaged over references built from
prior-predictive validation data. We adapt a posterior Monte Carlo estimator and
two forward-simulation estimators of this EIG. The latter approximate the
density of the learning data given the discrepancy, using a likelihood kernel or
a variational fit. We present four numerical examples, one of which is based on
a thermal validation challenge problem. The validation EIG can select a
different learning experiment from the parameter EIG, and the discrepancy
measure and the reference can also change the optimal design. Compared with the
posterior estimator, the forward-simulation estimators are more accurate and use
fewer model runs, and they recover the exact optimal design in nearly all
comparisons.
\end{abstract}

\keywords{
  expected information gain, mutual information, quantity of interest,
  conditional density estimation, variational bounds,
  Kullback--Leibler divergence
}

\section{Introduction}
\label{sec:introduction}

Computational models are crucial for predicting the behavior of physical
systems and supporting engineering decisions. Before their predictions can be
trusted, models must be \emph{validated}. In validation, the model's predictions are
compared with observations from \emph{validation experiments} to assess how
well the model represents the physical system for an intended
use~\citep{Oberkampf2006,Roy2011,Babuska2004}.
This comparison is the core of validation but not the whole of it. Validation
also interprets the agreement in context, extrapolates it to the conditions of
the intended use, and judges whether the model is adequate for that
use~\citep{Oberkampf2006,Roy2011,NationalResearchCouncil2012b}. The focus of this paper is on the comparison and its corresponding uncertainty. Within the broader enterprise of verification,
validation, and uncertainty quantification
(VVUQ)~\citep{Roy2011,NationalResearchCouncil2012b}, measurement uncertainty,
parameter uncertainty, and different forms of numerical error affect how this comparison
should be interpreted.

Parameter uncertainty, in particular, can obscure the outcome of validation.
Models often contain parameters---material properties, rate constants,
closure coefficients---that are not known precisely. Different plausible
parameter values produce different predictions and hence different levels
of agreement with the same validation observations. The validation assessment
then becomes uncertain itself. The model may agree closely with the data for
some parameter values and disagree for others, such that the analyst cannot
tell which situation prevails. Additional validation data can sharpen the
reference distribution against which the model is compared. Here, the validation data only define the reference and are held out from parameter
inference, so they do not reduce this parameter uncertainty.

A natural remedy is to perform a separate \emph{learning experiment} that
informs the uncertain parameters. Pairing calibration---the use of
observations from learning experiments, to infer parameters~\citep{Riedmaier2021}---with validation in
this way is common practice. For example, \citet{Mullins2016} use pull-in
voltages to calibrate the membrane thickness of microelectromechanical devices
and reserve pull-out voltages for validation. Keeping the two datasets
separate is important, since data used to infer the parameters no longer
provide an independent test of the model.\footnote{This is analogous to data
leakage in machine learning, where information from the test data enters model
training and makes the evaluation overly optimistic~\citep{Kaufman2012}.} The learning experiment may involve
different physics, observables, and controls from the validation experiment,
and may even be conducted after it; the two experiments are connected only
through the shared uncertain parameters. This raises the central question of
the present paper: \emph{how should the learning experiment be designed so that
its data best clarify the validation assessment?}

\begin{figure}[tb]
\centering
\begin{tikzpicture}[
  font=\small,
  blk/.style={draw, rounded corners=2pt, align=center, inner sep=4pt,
              minimum width=#1, fill=white},
  blk/.default=4.2cm,
  arr/.style={-{Stealth[length=2mm]}, semithick},
  grp/.style={draw=black!45, dashed, rounded corners=5pt, inner sep=5pt},
  note/.style={font=\footnotesize, align=center, text=black!70},
]
\node[blk=4.6cm, fill=black!8] (theta) at (0,0)
  {Shared uncertain parameters\\[1pt] $\Param\sim\pdf_\Param$};
\node[note] (llab) at (-4.2,-1.25) {Learning experiment (designed)};
\node[note] (vlab) at (4.2,-1.25) {Validation experiment (prescribed)};
\node[blk] (Y) at (-4.2,-2.1)
  {Learning data at design $\design$\\[1pt] $Y=G(\Param,\design)+\learnnoise$};
\node[blk] (W) at (4.2,-2.1)
  {Validation data\\[1pt] $W=F(\Param)+\valnoise$};
\node[blk] (post) at (-4.2,-4.1)
  {Learning-only posterior\\[1pt] $\pdf_{\Param|Y,\design}(\param|y,\design)$};
\node[blk=2.8cm] (cand) at (0,-4.1)
  {Predicted distribution\\ of validation data\\[1pt] $q_\Param$};
\node[blk] (ref) at (4.2,-4.1)
  {Validation reference\\[1pt] $\pref$ constructed from $w$};
\node[blk=5.6cm, fill=black!8] (Z) at (0,-6.35)
  {Validation discrepancy (QoI)\\[1pt] $Z=H(\pref,q_\Param)$};
\node[blk=7.0cm] (obj) at (0,-7.95)
  {Design objective:\quad
   $\design^*\in\argmax_{\design\in\designset}\,\mathcal{I}(Z;Y\,|\,\design)$};
\begin{scope}[on background layer]
  \node[grp, fit=(llab)(Y)(post)] (lgrp) {};
  \node[grp, fit=(vlab)(W)(ref)] (vgrp) {};
\end{scope}
\draw[arr] (theta.west) -| (lgrp.north);
\draw[arr] (theta.east) -| (vgrp.north);
\draw[arr] (theta) -- (cand);
\draw[arr] (Y) -- node[note, right] {Bayes' rule} (post);
\draw[arr] (W) -- node[note, right, align=left] {held out of\\ inference} (ref);
\draw[arr] (cand) -- (Z);
\draw[arr] (ref.south) |- (Z.east);
\draw[arr] (post.south) |- node[note, pos=0.2, right] {induces $\pdf(z|y,\design)$} (Z.west);
\draw[arr] (Z) -- (obj);
\draw[arr, dashed] (obj.west) -| ($(lgrp.west)+(-0.3,0)$)
  |- node[note, pos=0.25, above, sloped] {select $\design$} (Y.west);
\end{tikzpicture}
\caption{Overview of goal-oriented design of a learning experiment for model
validation. The learning and validation experiments share the uncertain
parameters~$\Param$. Learning data update the parameters through Bayes' rule,
while validation data are used only to construct the reference~$\pref$. The
validation discrepancy~$Z$ compares the model's predicted distribution of
validation data with this reference, and the learning design is chosen to
maximize the expected information gain in~$Z$.}
\label{fig:schematic}
\end{figure}
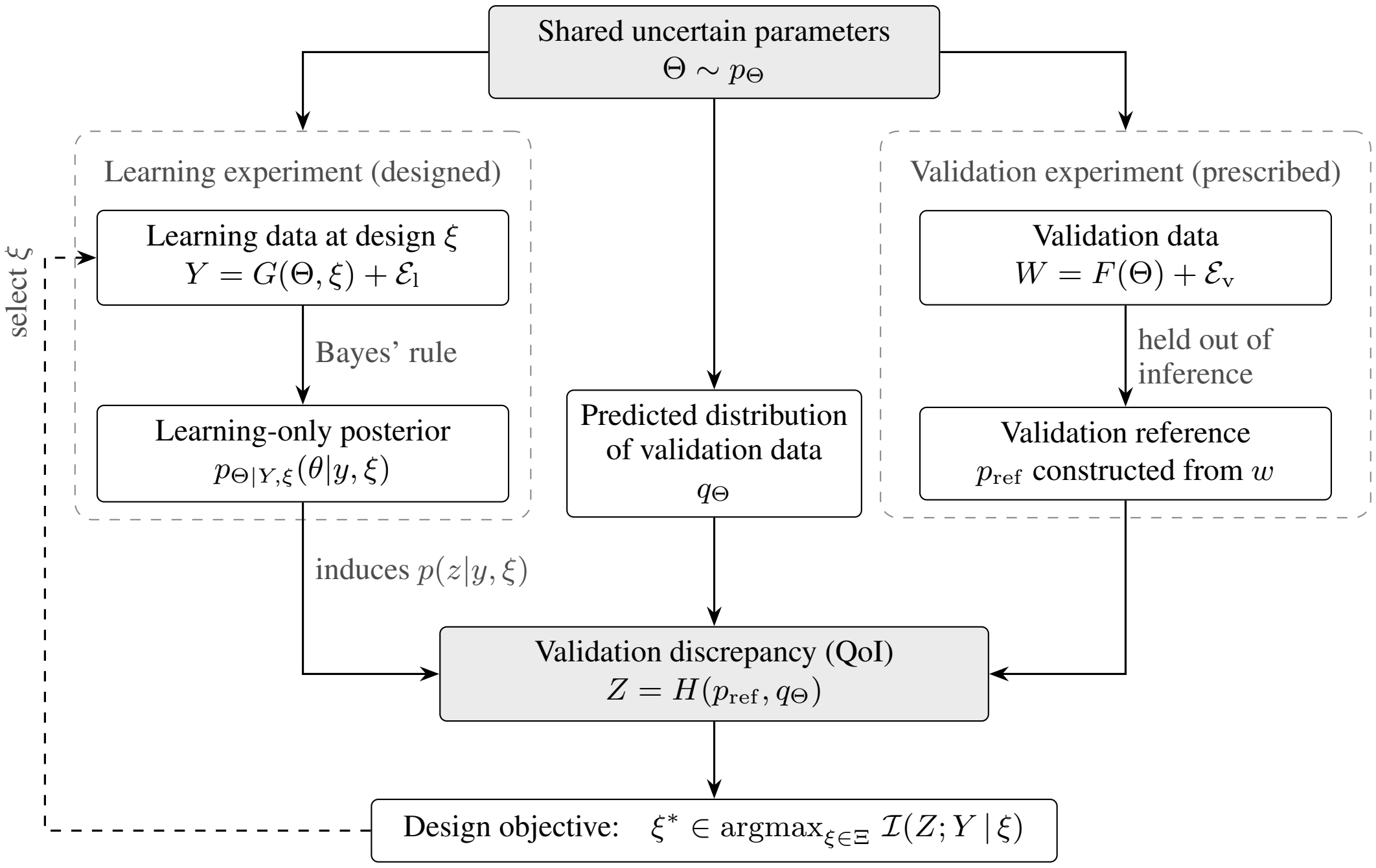

We address this question through Bayesian goal-oriented optimal experimental
design (GO-OED)~\citep{Zhong2026}. Optimal experimental design (OED) casts the
selection of an experiment as the maximization of an expected
utility~\citep{Chaloner1995,Ryan2016,Rainforth2024,Huan2024a}, and the
expected information gain (EIG)~\citep{Lindley1956} is a common choice. GO-OED directs this
information toward a quantity of interest (QoI) that depends on the
parameters, rather than toward the parameters themselves~\citep{Bernardo1979}.
Our key observation is that the validation assessment can itself be treated as such a QoI. For a fixed reference distribution constructed from validation observations,
each parameter value yields a realization of a user-chosen
\emph{validation discrepancy} between the model's predicted distribution of
the validation data and that reference. Parameter uncertainty thus induces a
distribution over discrepancies. Data from a learning experiment update this
distribution through Bayesian inference on the parameters. We then select the learning design that maximizes
the EIG in the validation discrepancy. Figure~\ref{fig:schematic}
illustrates this setup.

\subsection{Validation comparisons and their interpretation}
\label{sec:intro-validation}

A validation comparison can use point values, or it can account for
uncertainty in the predictions, the observations, or
both~\citep{Maupin2018}. The comparison may
concern individual responses, moments, event probabilities, marginal
distributions, or joint distributions that include dependence. For correlated
responses, \citet{Rebba2006} construct
aggregate comparisons from classical hypothesis tests and Bayes factors, and
\citet{Li2014} use multivariate probability integral transforms to construct
discrepancies at one or several conditions. The intended use and the available
observations guide which comparison is appropriate and how it informs
decisions~\citep{Riedmaier2021,Lee2019}. Established choices include the area metric, which compares distribution
functions~\citep{Ferson2008,Gardner2019}, and the Kullback--Leibler (KL)
divergence between reference and predicted
distributions~\citep{Farrell2014,Gardner2019,Maupin2018}. We refer to such a
choice of comparison as a \emph{validation discrepancy measure}, and to its
value as a \emph{validation discrepancy}. This notion differs from the model-discrepancy
(inadequacy) function of \citet{Kennedy2001}, which is part of the
statistical model and is calibrated jointly with the parameters. Here, the
discrepancy summarizes the disagreement between a predicted and a reference
distribution.

A validation discrepancy contributes quantitative evidence about confidence in
predictions, but its interpretation depends on the quantities compared, their
units, and the sensitivity of the measure to particular features of the
observations. \citet{Mullins2016} propagate surrogate uncertainty into a
distribution over a tolerance-based validation measure, and \citet{Ling2013}
separate the computation of such a measure from the thresholds used for model
acceptance. When the target quantities or operating conditions are
experimentally inaccessible, the relevance of validation evidence must also be
assessed, as \citet{Oliver2015} do for composite models. The objective
developed in this paper addresses
one component of this larger assessment, namely the parameter-induced
uncertainty in a chosen validation discrepancy. Reducing this uncertainty may
strengthen or weaken confidence in the model, depending on the agreement the
learning data reveal.

\subsection{Experimental design for goal-oriented inference and validation}
\label{sec:intro-oed}

Goal-oriented design criteria have been developed in several settings. When
the observation and QoI maps are linear
and the prior and noise are Gaussian, goal-oriented D-optimal criteria can be
evaluated from covariances and approximated with low-rank
structure~\citep{Attia2018,Wu2023}. For nonlinear models,
\citet{Liepe2013} select feasible experiments that maximize mutual information
with model predictions under a target condition that is difficult to test
directly, and a related active-learning criterion
averages predictive information over a prescribed distribution of target
inputs~\citep{BickfordSmith2023}. Goal-oriented design can also be based on
posterior variance~\citep{Vanlier2012,Neuberger2025}.

Computing the EIG requires integrating over prospective observations and the
inference that would follow from each of them. For nonlinear observation
and QoI maps, \citet{Zhong2026} combine nested Monte Carlo estimation,
posterior sampling, and kernel density estimation. For implicit models,
\citet{Kleinegesse2021} develop neural mutual-information lower bounds for
parameter inference, model discrimination, and future prediction, while
\citet{Chakraborty2024} combine approximate Bayesian computation with
density-ratio estimation for nonlinear GO-OED. \citet{Shen2025} develop
variational sequential OED, whose objectives include information about
predictive QoIs alongside parameters and model identity, and \citet{Cheng2026} develop a variational GO-OED estimator for
QoIs whose distributions have an atom together with a continuous component.
We adapt similar estimators to a validation discrepancy defined
relative to a prescribed reference, and we examine how this comparison
changes the learning design.

Experimental design has also been used to select validation tests themselves.
\citet{Jiang2006} choose validation inputs by both minimizing and maximizing
the expected KL discrepancy between model-output and experimental-output
distributions, so that the resulting comparison can conclusively support or
refute the model. \citet{PaquetteRufiange2023} select
validation scenarios and observations by comparing sensitivity-based
influence matrices with those of a predictive QoI, thereby identifying tests
relevant to a prescribed prediction scenario. \citet{Ao2017} design
accelerated life tests to estimate a statistical stress--life model; the
resulting extrapolated life distribution at nominal conditions supplies the
experimental side of a comparison with a fixed, simulation-predicted life
distribution. Their criterion, based on the predicted uncertainty of an area
discrepancy, reduces uncertainty in the validation assessment by designing the
tests that supply its experimental evidence. \citet{Mullins2016b} quantify
the uncertainty of a validation assessment under sparse and imprecise data and
choose the numbers of calibration and validation tests to reduce the
uncertainty of a model prediction under a cost constraint. Our setting differs by using the held out validation data to define the reference and designing a separate learning experiment to update the assessed model's parameters. We specify the
learning and validation models separately and select learning designs by
their EIG in the discrepancy.

\subsection{Contributions and outline}
\label{sec:intro-contributions}

This paper makes the following contributions.
\begin{enumerate}
\item We formulate an information-theoretic GO-OED problem for separate
  learning and validation experiments that are connected through shared
  parameters, with a user-chosen discrepancy relative to held-out validation
  evidence as the QoI.
\item We define design objectives for an available validation reference
  (Version~I) and for a prospective reference (Version~II). The prospective
  objective averages the fixed-reference EIG over possible validation datasets,
  while still using only the learning data for parameter inference.
\item We adapt a posterior Monte Carlo estimator and two forward-simulation
  estimators---a likelihood kernel and a variational bound---to these
  objectives. The forward-simulation estimators approximate the density of the
  learning data given the discrepancy and need only forward simulations. We
  also show that one-to-one transformations of the discrepancy leave the EIG
  unchanged, which provides exact checks of the estimators. To verify the
  results, we refine each source of numerical error separately.
\item Through numerical studies with linear-Gaussian, mean-and-variance,
  thermal, and ten-parameter models, we show that the validation EIG can select
  a different learning experiment from the parameter EIG, explain the
  difference through the posteriors that each design shrinks, and show that the
  discrepancy measure and the validation reference can change the selected
  experiment. We also show that the forward-simulation estimators are more
  accurate than the posterior Monte Carlo estimator and use fewer model runs.
\end{enumerate}
The code for the numerical experiments is available at \url{https://github.com/cfkawa/GO_OED_MV}.

The remainder of this paper is organized as follows.
Section~\ref{Formulation} defines the learning and validation models, the
validation QoI, and the two design objectives. Section~\ref{Methods}
describes the numerical estimators. Section~\ref{sec:numerical-experiments}
assesses estimator accuracy and examines how the validation goal changes the
learning design. Section~\ref{sec:conclusions} summarizes the findings and
discusses the scope and limitations of the approach. The appendix gives
additional numerical details and settings.

\section{Problem formulation}
\label{Formulation}

This section formulates the design of learning experiments for model
validation as a GO-OED problem. We first describe the learning experiment and
Bayesian parameter inference (Section~\ref{sec:learning-experiment}), and then
the validation experiment and the validation discrepancy that we use as the QoI (Section~\ref{sec:validation-qoi}). We next define two design objectives,
one for a validation reference that is already available
(Version~I, Section~\ref{sec:version-i}) and one for a reference of prospective validation data (Version~II,
Section~\ref{sec:version-ii}). Finally, Section~\ref{sec:discrepancy-equivalence}
establishes when different discrepancy measures lead to the same design.

Throughout, uppercase symbols denote random quantities and lowercase symbols
their realizations. Densities~$\pdf$ may represent probability mass functions
and mixed distributions; every density ratio uses the same dominating measure
for its numerator and denominator. All logarithms are natural, so that
information is measured in nats.

\subsection{Learning experiment and Bayesian parameter inference}
\label{sec:learning-experiment}

Let $\Param$ denote the vector of uncertain model parameters, with realization
$\param\in\paramset\subseteq\RR^p$ and prior density~$\pdf_\Param$. We assume,
as is common practice, that prior knowledge of~$\Param$ does not depend on the design
of the learning experiment. A learning experiment performed at
design~$\design\in\designset\subseteq\RR^d$ produces observations~$Y$, with
realization $y\in\mathcal{Y}\subseteq\RR^n$, through the observation model
\begin{equation}
    Y=G(\Param,\design)+\learnnoise,
    \label{eq:observation_model}
\end{equation}
where $G$ is the learning forward model and $\learnnoise$ is the observation
error, independent of~$\Param$, with realization
$\epsilon_{\mathrm l}\in\RR^n$ and density~$\pdf_{\learnnoise}$. The
observation model induces the likelihood
$\pdf_{Y|\Param,\design}(y|\param,\design)$. After observing $Y=y$, Bayes' rule
updates the prior to the posterior,
\begin{align}
    \pdf_{\Param|Y,\design}(\param|y,\design)
    &=\frac{\pdf_{Y|\Param,\design}(y|\param,\design)\,\pdf_\Param(\param)}
            {\pdf_{Y|\design}(y|\design)},
    \label{eq:bayes}\\
    \pdf_{Y|\design}(y|\design)
    &=\EE_\Param\!\left[
        \pdf_{Y|\Param,\design}(y|\Param,\design)\right],
    \label{eq:evidence}
\end{align}
where the evidence (or prior predictive density) $\pdf_{Y|\design}$ is assumed
positive and finite at the observed~$y$. When no ambiguity arises, we
abbreviate these densities as $\pdf(\param)$, $\pdf(y|\param,\design)$,
$\pdf(\param|y,\design)$, and $\pdf(y|\design)$. The posterior describes what
the learning data reveal about the parameters; in the following, we propagate
it to the validation assessment. 

\subsection{Validation experiment and validation discrepancy}
\label{sec:validation-qoi}

The validation experiment is prescribed. Its observables, measurement
conditions, and error model are fixed and do not change with the learning
design. Let $W$ denote the entire validation dataset, including any repeated
measurements, with realization
$w\in\mathcal{Y}_{\mathrm v}\subseteq\RR^{n_{\mathrm v}}$. With additive error,
the validation model is
\begin{equation}
    W=F(\Param)+\valnoise,
    \qquad \valnoise\sim\pdf_{\valnoise},
    \label{eq:validation-model}
\end{equation}
where $F$ is the model being considered for the validation problem, evaluated at the prescribed validation conditions,
and $\valnoise$ is the validation error, with realization
$\epsilon_{\mathrm v}\in\RR^{n_{\mathrm v}}$. The parameter~$\Param$ and the
errors $\learnnoise$ and $\valnoise$ are mutually independent, and the error
distributions are prescribed. Parameter-dependent error scales can be
accommodated through $W=F(\Param)+S_{\mathrm v}(\Param)\valnoise$, where the
prescribed matrix $S_{\mathrm v}(\param)$ scales an independent base error.
Either form defines, at each fixed~$\param$, a density $q_\param(w)$ for the
validation data. We emphasize that $q_\param$ is the model's \emph{predicted
distribution} of the validation data, which retains the variability of the
validation observations, rather than a single point prediction.

What is (or will be) observed in the validation experiment is summarized by a
\emph{reference} density~$\pref$ constructed from the validation data. When the
comparison concerns the entire dataset, $\pref$ and $q_\param$ are
distributions on the same space. When it concerns selected marginals or
statistics, the comparison uses their corresponding distributions; for
instance, repeated measurements of a scalar response can be used to estimate a
reference marginal without estimating the full joint distribution. We
write~$s$ for a generic value in this comparison space, reserving~$w$ for
validation data. A chosen discrepancy measure~$H$ then assigns to each
parameter value the validation discrepancy
\begin{equation}
    z(\param;\pref)
    =H(\pref,q_\param),
    \label{eq:goal_model}
\end{equation}
where $H$ selects the compared quantities as well as their measured discrepancy. We call
$z(\cdot;\pref)$ the \emph{discrepancy map} and assume that it is measurable
and finite almost surely under the prior. Distances and divergences between
distributions~\citep{Gardner2019}, as well as differences between selected
features such as moments or exceedance probabilities, all provide possible
choices of~$H$. The KL, area, and Kolmogorov discrepancies below
are nonnegative, with smaller values indicating closer agreement.

\paragraph{Kullback--Leibler discrepancy}
For an entire dataset, the KL discrepancy is
\begin{equation}
    z(\param;\pref)
    =\DKL\!\left(\pref\,\|\,q_\param\right)
    =\EE_{S\sim\pref}\!\left[
      \log\!\left(\frac{\pref(S)}{q_\param(S)}\right)\right],
    \label{eq:kl-validity-index}
\end{equation}
and a marginal comparison uses the same expression with the selected
marginals. This quantity measures the expected loss in log density incurred
by representing reference outcomes with the predicted distribution
$q_\param$; \citet{Farrell2014} use this direction of the KL divergence to
compare an all-atom reference with a parameter-dependent coarse-grained
molecular model. A finite value requires the reference to be absolutely
continuous with respect to the predicted distribution and the expected log
ratio to be finite. A discrete empirical reference and a continuous predicted
distribution therefore give an infinite KL discrepancy, and in that case one
should use a compatible fitted reference or a different discrepancy.

\paragraph{Distribution-function discrepancies}
For a scalar response or statistic, let
$\cdf_{\mathrm{ref}}$ and $\cdf_\param$ denote the reference and predicted
distribution functions. Two common comparisons are the area
metric and the Kolmogorov distance,
\begin{align}
    H_{\mathrm{area}}(\pref,q_\param)
    &=\int\left|\cdf_{\mathrm{ref}}(s)-\cdf_\param(s)\right|\,\mathrm{d}s,
    \label{eq:area-validity-index}\\
    H_{\mathrm K}(\pref,q_\param)
    &=\sup_s\left|\cdf_{\mathrm{ref}}(s)-\cdf_\param(s)\right|.
    \label{eq:kolmogorov-validity-index}
\end{align}
The area metric equals the one-dimensional Wasserstein distance of order
one, is finite when both distributions have finite first moments, and carries
the units of the compared quantity~\citep{Ferson2008,Gardner2019}. The Kolmogorov distance
is the largest difference in cumulative probability and lies in
$[0,1]$~\citep{Gardner2019}. Unlike KL, both admit empirical references.

\medskip
We treat the choice of~$H$ as an input determined by the application. Several
discrepancies can also be combined into a vector-valued QoI, whose joint
distribution then enters the design objective. Our numerical experiments
compare KL, area, and Kolmogorov discrepancies for scalar response marginals,
and use a signed mean discrepancy for an analytical check.

\subsection{Design with an available validation reference (Version~I)}
\label{sec:version-i}

Suppose that a reference~$\pref$ is available when the learning experiment is
designed, for example because the validation experiment has already been
completed. Holding the reference, the validation model, and the discrepancy
measure fixed across all candidate designs, we define the \emph{validation
QoI}
\begin{equation}
    Z=z(\Param;\pref).
    \label{eq:known-validation-qoi}
\end{equation}
At a fixed~$\param$, the variability of the validation observations is already
represented within $q_\param$, and the discrepancy $z(\param;\pref)$ is
deterministic. The uncertainty in~$Z$ therefore stems entirely from parameter
uncertainty, and it is precisely this uncertainty that the learning experiment
can reduce. Version~I conditions on a fixed reference; the additional
uncertainty from estimating that reference with finite validation data is
outside its scope.

Propagating the prior and the learning-only posterior~\eqref{eq:bayes} through
the discrepancy map gives the prior and posterior densities of~$Z$,
$\pdf_Z(z)$ and $\pdf_{Z|Y,\design}(z|y,\design)$, also written $\pdf(z)$ and
$\pdf(z|y,\design)$. Since the parameter posterior is absolutely continuous with
respect to the prior, the same holds for the distributions of~$Z$, and the
prior of~$Z$ supplies a common dominating measure even when $Z$ has atoms or
lacks an ordinary density. (The numerical estimators of
Section~\ref{Methods} impose further density assumptions.) Following
\citet{Lindley1956} and \citet{Bernardo1979}, we measure the information that
learning data~$y$ provide about the discrepancy by the KL divergence from the
prior to the posterior of~$Z$,
\begin{equation}
    u(\design,y)=\DKL\!\left(
        \pdf_{Z|Y,\design}(\cdot|y,\design)\,\big\|\,\pdf_Z\right).
    \label{eq:realized-utility}
\end{equation}
This utility compares two distributions of the \emph{discrepancy}. It should
not be confused with the KL discrepancy~\eqref{eq:kl-validity-index}, whose
arguments are the reference and predicted distributions of the
\emph{validation data}. Since the outcome of the learning experiment is not
known before it is performed, we average the utility over the prior predictive
distribution of~$Y$ to obtain the goal-oriented EIG,
\begin{align}
    U_{\mathrm I}(\design)&=\EE_{Y|\design}\!\left[u(\design,Y)\right]
             =\mathcal{I}(Z;Y|\design)
    \label{ExpectedUtility}\\
    &=\EE_{Y,Z|\design}\!\left[
        \log\!\left(\frac{\pdf_{Z|Y,\design}(Z|Y,\design)}
                            {\pdf_Z(Z)}\right)\right],
    \label{eq:utility-density}
\end{align}
where $\mathcal I$ denotes mutual information. The joint expectation in
\eqref{eq:utility-density} draws~$\Param$ from the prior, generates learning
data at design~$\design$, and evaluates the discrepancy at the same parameter. We
assume that the EIG is finite for all designs compared.

The intuition behind this objective is that a learning experiment is valuable
for validation when its outcome is expected to change our belief about the
discrepancy substantially. The objective is neutral with respect to the
direction of that change, so data that reveal close agreement and data that
reveal clear disagreement both contribute. The EIG thus rewards experiments
that \emph{resolve} the validation assessment, not experiments that make the
model appear adequate.

It is instructive to contrast~\eqref{ExpectedUtility} with the EIG in the
parameters, $\mathcal I(\Param;Y|\design)$, and with the EIG in the
predicted validation distribution, $\mathcal I(V;Y|\design)$, which we call the
predictive EIG. Here $V=\psi(\Param)$ is in one-to-one correspondence
with~$q_\Param$ (for
example, the predicted mean and log standard deviation of a Gaussian). Since
$Z$ depends on $\Param$ only through $q_\Param$, and $Y$ is conditionally
independent of $(V,Z)$ given~$\Param$, the data-processing
inequality~\citep[Section~2.8]{Cover2006} gives
\begin{equation}
    \mathcal I(Z;Y|\design)\leq\mathcal I(V;Y|\design)
    \leq\mathcal I(\Param;Y|\design).
    \label{eq:information-ordering}
\end{equation}
Parameter EIG rewards information about every parameter combination, including
those that do not affect the validation prediction. Predictive EIG rewards
information about every feature of the predicted distribution, including
those to which the chosen discrepancy is insensitive. The validation
objective retains only the information relevant to the prescribed comparison,
and its maximizer can therefore differ from both alternatives. When the
maximum is attained, an optimal learning design satisfies
\begin{equation}
    \design^*\in\argmax_{\design\in\designset}U_{\mathrm I}(\design).
    \label{optimaldesign}
\end{equation}
When we need to display the fixed reference explicitly, we write
$U_{\mathrm I}(\design;\pref)$.

\subsection{Design with a prospective validation reference (Version~II)}
\label{sec:version-ii}

The learning experiment may also need to be designed before any validation
observations are available. In this case the reference is itself uncertain,
and we average the Version~I objective over the validation datasets that
might be observed. The validation conditions, number of measurements, error
model, and rule for estimating the reference all remain fixed. To weight the
possible datasets, a planning parameter~$\Param^{\mathrm v}$ is drawn from
the prior and generates an entire validation dataset, so that $W$ has the prior predictive density
\begin{equation}
    \pdf_W(w)=\EE_{\Param^{\mathrm{v}}\sim\pdf_\Param}\!\left[
        q_{\Param^{\mathrm{v}}}(w)\right].
    \label{eq:validation-planning}
\end{equation}
The planning draw is independent of the parameter draws used to assess the
learning experiment. This construction weights the possible validation
datasets while retaining the same prior and the same learning-only inference
for each of them; it does not imply that physical learning and validation
measurements are independent (Remark~\ref{rem:posterior-weights}). In practice, a dataset is drawn by sampling
$\param^{\mathrm v}$ from the prior and simulating
from~\eqref{eq:validation-model} at that parameter; the density~$\pdf_W$ is never
evaluated. This planning distribution is generated by the model itself, so it
does not represent model-form error. The reference is uncertain only through
the planning parameter and the validation measurement error. Once the
validation data are collected, the assessment uses the actual reference
(Version~I).

A prescribed estimation rule maps each dataset~$w$ to a reference density
$\pref(\cdot\,;w)$, where the first argument is the point at which the density
is evaluated and $w$ indicates the dataset from which it is constructed. For
example, fitting a Gaussian to repeated measurements of a scalar response
gives $\pref(s;w)=\Normal(s;\bar w,\hat\sigma_w^2)$, where $\bar w$ and
$\hat\sigma_w^2$ are the sample mean and variance. The corresponding validation QoI is
\begin{equation}
    Z_w=z_w(\Param)
    =H\!\left(\pref(\cdot;w),q_\Param\right),
    \label{eq:prospective-validation-qoi}
\end{equation}
where $H$ may again concern the full dataset or selected marginals. We call a
validation dataset~$w$, together with the reference~$\pref(\cdot;w)$ and the
discrepancy map~$z_w$ that it determines, a \emph{reference scenario}.
Version~II averages over reference scenarios, whereas Version~I uses a single,
given reference. We assume
jointly measurable reference and discrepancy maps, with discrepancies that are finite almost
surely under the prior for $\pdf_W$-almost every dataset; a KL discrepancy
additionally requires the compatible distributions described in
Section~\ref{sec:validation-qoi}. In each reference scenario, the prior of~$Z_w$ is induced by the same
parameter prior, and its posterior uses only the learning-data
posterior~\eqref{eq:bayes}. The prospective objective averages these
separate fixed-reference EIGs,
\begin{equation}
    U_{\mathrm{II}}(\design)
    =\EE_{W\sim\pdf_W}\!\left[
        U_{\mathrm{I}}\!\left(\design;
        \pref(\cdot;W)\right)\right],
    \label{eq:prospective-utility}
\end{equation}
which we assume is finite for the designs compared. Since the planning
density and the estimation rule do not depend on the learning design or its
outcome, the scenarios carry the product weights $\pdf_W(w)\pdf(y|\design)$.
Equivalently, under this product law, $U_{\mathrm{II}}(\design)$ is the
conditional mutual information $\mathcal I(Z_W;Y|W,\design)$. When the
maximum is attained, the prospective optimal design satisfies
\begin{equation}
    \design^*\in\argmax_{\design\in\designset}U_{\mathrm{II}}(\design).
    \label{eq:prospective-optimaldesign}
\end{equation}
Once validation data~$w$ become available, the learning experiment for that
realized reference is designed with Version~I.

\begin{remark}[Coupled learning and validation data]
\label{rem:posterior-weights}
If the learning and validation data are generated by the same true parameter
and are conditionally independent given it, their joint predictive density is
\[
    \pdf(y,w|\design)=\pdf(y|\design)\,\pdf_{W|Y,\design}(w|y,\design),
    \qquad
    \pdf_{W|Y,\design}(w|y,\design)
    =\EE_{\Param|Y=y,\design}\!\left[q_\Param(w)\right].
\]
Averaged over learning outcomes, $\pdf_{W|Y,\design}$ recovers~$\pdf_W(w)$, so each
validation dataset receives the same marginal weight as
in~\eqref{eq:prospective-utility}. The joint weights differ, however, because learning
outcomes and validation datasets that indicate the same parameter values are
weighted together. Under this coupled law, $W$ is informative about~$\Param$,
and conditioning on it would bring validation data into the prior and
posterior of the discrepancy, contrary to our intended held-out inference. We therefore retain the product
weights $\pdf(y|\design)\pdf_W(w)$ throughout.
\end{remark}

\subsection{Equivalent validation discrepancies}
\label{sec:discrepancy-equivalence}

Different discrepancy measures do not necessarily lead to different designs.
Information-based design criteria are invariant under invertible
transformations of the target~\citep{Bernardo1979}, and the data-processing
inequality~\citep[Section~2.8]{Cover2006} gives the following result for
discrepancies.

\begin{proposition}[Invariance under discrepancy transformations]
\label{prop:discrepancy-invariance}
Fix the reference, the parameter prior, and the learning model. Let
$Z_1=z_1(\Param)$ and $Z_2=z_2(\Param)$ be the discrepancies given by two discrepancy
measures. Suppose that $Z_2=T(Z_1)$ almost surely, where $T$ is a measurable
bijection between full-probability subsets of their ranges with a
measurable inverse. Then, for every learning design,
\begin{equation}
 \mathcal I(Z_2;Y|\design)=\mathcal I(Z_1;Y|\design).
 \label{eq:score-information-invariance}
\end{equation}
Consequently, the two objectives have the same maximizers.
\end{proposition}

\begin{proof}
Apply the data-processing inequality to $T$ and to its inverse.
\end{proof}

In particular, changing units or applying a strictly increasing or decreasing
scalar transformation preserves the exact EIG and its maximizers. The
bijection is required only on discrepancy values attained under the prior; outside
that set, the two discrepancy measures need not be related. For example, if
the predicted mean satisfies $\mu_\Param\geq\mu_{\mathrm{ref}}$ almost surely
under the prior, the signed and absolute mean differences yield the same EIG.
For a many-to-one transformation
with finite EIG, the chain rule for mutual information shows that equality
holds exactly when $\mathcal I(Z_1;Y|Z_2,\design)=0$, that is, when the
information discarded by~$T$ is irrelevant to the learning observation.

As an example, consider scalar Gaussian reference and predicted distributions
with a common fixed variance $\sigma^2>0$. Let $R=|\mu_\Param-\mu_{\mathrm{ref}}|$
be the absolute difference in means and $\cdf_0$ the standard normal distribution function. The
three discrepancies then satisfy
\begin{equation}
 Z_{\mathrm{area}}=R,\qquad
 Z_{\mathrm{KL}}=\frac{R^2}{2\sigma^2},\qquad
 Z_{\mathrm K}=2\cdf_0\!\left(\frac{R}{2\sigma}\right)-1.
 \label{eq:gaussian-metric-equivalence}
\end{equation}
Each discrepancy determines~$R$, so all three induce the same EIG and the same
optimal design. This equivalence provides an exact check for numerical
estimators. The choice of discrepancy can change the exact objective only
when the discrepancies retain different information about the predictions; a
predicted distribution with uncertain mean \emph{and} variance is the simplest
such case, although even then the objectives may coincide for a particular
learning model. Finally, finite-sample estimates can depend on how the
discrepancy is represented, even when the exact objectives coincide, a point we return to
in Section~\ref{Methods}.

\section{Numerical methods}
\label{Methods}

The EIG~\eqref{ExpectedUtility} rarely admits a closed form. Its estimation is
also more involved than that of the standard parameter EIG, because the
distribution of the validation QoI is defined only implicitly, through the
discrepancy map applied to parameter samples. Two approaches are available,
corresponding to the two symmetric forms of mutual information. The
\emph{posterior approach} works with the discrepancy densities $\pdf(z|y,\design)$
and $\pdf(z)$ in~\eqref{eq:utility-density}. It requires posterior sampling by Markov chain Monte Carlo (MCMC)
for every simulated learning outcome and kernel density estimation (KDE)
in~$z$, and
we adapt the GO-OED estimator of \citet{Zhong2026} for this purpose
(Section~\ref{sec:posterior-mc}). The \emph{conditional-likelihood approach}
instead works with the learning-data densities $\pdf(y|z,\design)$ and
$\pdf(y|\design)$, which can be approximated using just forward simulations
(Section~\ref{sec:reverse-estimation}). We
call the resulting likelihood-kernel and variational estimators the
\emph{forward-simulation estimators}, since they require only forward runs of
the models, with no posterior sampling.
Version~II averages these fixed-reference calculations over prospective
references (Section~\ref{sec:version-ii-computation}).
Table~\ref{tab:estimator-summary} summarizes the three estimators.

\begin{table}[tb]
\centering
\caption{Summary of the EIG estimators considered in this paper. BA denotes
the Barber--Agakov bound.}
\label{tab:estimator-summary}
\small
\begin{tabular}{L{2.6cm}L{2.7cm}L{3.1cm}L{4.6cm}}
\toprule
Estimator & Density ratio & Main computations & Principal numerical errors\\
\midrule
Posterior Monte Carlo (Section~\ref{sec:posterior-mc})
 & $\pdf(z|y,\design)/\pdf(z)$
 & MCMC for each simulated outcome; discrepancy KDEs
 & Posterior sampling; discrepancy density estimation (bandwidth, tails, support); outer Monte Carlo\\[2pt]
Likelihood kernel (Section~\ref{sec:reverse-estimation})
 & $\pdf(y|z,\design)/\pdf(y|\design)$
 & Forward simulations; likelihood evaluations
 & Neighborhood approximation; marginal integration; evaluation Monte Carlo\\[2pt]
Variational BA (Section~\ref{sec:variational-eig})
 & $\pdf(y|z,\design)/\pdf(y|\design)$
 & Forward simulations; training a conditional density
 & Variational gap (family, training data, optimization); marginal integration; evaluation Monte Carlo\\
\bottomrule
\end{tabular}
\end{table}

\subsection{Evaluating the validation discrepancy}
\label{sec:discrepancy-computation}

For a fixed reference, $z(\param;\pref)$ is a deterministic function
of~$\param$ (Section~\ref{sec:version-i}), and its numerical
evaluation must preserve this property. If the evaluation introduced
randomness, for example by replacing~$q_\param$ with a simulated validation
dataset at~$\param$ or with a distribution fitted to one, the discrepancy would
also depend on simulation noise that the learning data cannot reduce. The EIG
would then refer to a different QoI, and its value would depend on numerical
settings such as the number of simulated replicates. In Version~II, the same
holds within each reference scenario.

The discrepancy is evaluated with analytical formulas or numerical
integration. The Gaussian KL discrepancy has a closed
form~\citep[Eq.~(A.23)]{Rasmussen2006} and, when the predicted covariance is
fixed, reduces to a constant plus half the squared Mahalanobis distance between
the predicted and reference means, measured with that covariance. More
generally, the KL discrepancy differs from the cross-entropy
$\EE_{S\sim\pref}[-\log q_\param(S)]$ only by the entropy of the reference,
which does not depend on~$\param$. By
Proposition~\ref{prop:discrepancy-invariance}, the two discrepancies give the
same EIG, so the KL discrepancy requires only reference samples and
evaluations of the predicted density, provided that the reference has a
density with finite entropy and the KL divergence is finite. Area and
Kolmogorov discrepancies require the reference and predicted distribution
functions, and discrepancies of moments or exceedance probabilities require
only the selected features.

When the discrepancy map must itself be approximated, the approximation must
also be deterministic. For example, when the cross-entropy has no closed form,
it can be approximated by Monte Carlo with draws $s_1,\dots,s_{N_{\mathrm{ref}}}\sim\pref$. New draws for
each parameter value would again make the discrepancy random given~$\param$.
Drawing them once and reusing them for every parameter value and design instead
gives a deterministic approximate discrepancy map, so all designs are compared
on the same QoI. The remaining error is a fixed bias in the map rather than
noise. It does not decrease as the EIG sample sizes grow, and $N_{\mathrm{ref}}$
is therefore refined separately.

\subsection{Posterior Monte Carlo estimation}
\label{sec:posterior-mc}

The first estimator follows the form~\eqref{eq:utility-density} directly. We
call a stored batch of simulated parameter samples, together with the model
outputs computed and the learning data simulated from them, a \emph{bank}.
Reusing a bank avoids repeating these simulations. Where a bank is reused
across designs, the estimates at different designs share random draws. This is
an instance of common random numbers, which \citet[Section~2.4]{Huan2013} use
to reduce the variance of gradient estimates and \citet[Section~2.2.2]{Huan2014}
use to make a sample average approximation deterministic in the design. A
prior bank of
$N_{\mathrm{prior}}$ independent prior samples gives a KDE~$\widehat\pdf_0$ of the prior discrepancy density. This KDE depends on
the reference but not on the design, so for a fixed reference it is fitted
once and reused for every design. For each of
$N_{\mathrm{out}}$ simulated learning outcomes, we draw
$\bar\param_i\sim\pdf_\Param$ and $y_i\sim\pdf(\cdot|\bar\param_i,\design)$.
MCMC, which does not require the evidence, then
generates two groups of posterior samples $\param_{ij}^{(a)}$ conditional
on~$y_i$, for $a\in\{1,2\}$ and $j=1,\dots,M_a$, using independent chains with
independent random streams and initializations. The outcomes and their
posterior samples form the \emph{posterior bank}. Because the posterior depends
on the design and the outcome but not on the reference, a new posterior bank is
generated for each design, and the same bank can be reused for any reference
(Section~\ref{sec:version-ii-computation}). Each posterior sample gives the
discrepancy sample $z_{ij}^{(a)}=z(\param_{ij}^{(a)};\pref)$. For a scalar
continuous discrepancy, each group is used to fit a
KDE~$\widehat\pdf_i^{(a)}$ of the posterior discrepancy density
$\pdf(z|y_i,\design)$, which is then evaluated at the samples of the
\emph{other} group. This cross-fitting gives the nested Monte Carlo
estimator
\begin{equation}
\begin{split}
 \widehat u_i
 &=\frac12\sum_{a=1}^2\frac1{M_a}\sum_{j=1}^{M_a}
 \log\!\left(
 \frac{\widehat\pdf_i^{(3-a)}(z_{ij}^{(a)})}
      {\widehat\pdf_0(z_{ij}^{(a)})}\right),\\
 \widehat U_{\mathrm I}(\design)
 &=\frac1{N_{\mathrm{out}}}\sum_{i=1}^{N_{\mathrm{out}}}\widehat u_i.
\end{split}
\label{eq:cross-fitted-nmc}
\end{equation}
Separating fitting from evaluation in this way corresponds to the
splitting-data estimate of entropy~\citep{Beirlant1997}. A KDE evaluated at its
own fitting samples contains each sample's own kernel, so this in-sample
evaluation inflates the posterior log density as the bandwidth decreases.
Evaluated out of sample, its expected log density is a negative cross-entropy,
which cannot exceed the negative entropy that it estimates. When the chains
have reached stationarity, cross-fitting therefore ensures that the posterior
log-density term is not overestimated in expectation, for any bandwidth. This
requires independent groups of chains, because autocorrelated draws within a
single chain act as near-copies of one another. The prior KDE has the opposite
effect and tends to raise the estimate.

The KDE also depends on the coordinate in which the discrepancy is
represented, although the exact EIG does not
(Proposition~\ref{prop:discrepancy-invariance}). We therefore apply this
estimator to both~$Z$ and~$\sqrt Z$ in Section~\ref{sec:numerical-experiments}.
For a nonnegative discrepancy, the kernels are reflected at zero, so that each
KDE is a density on~$[0,\infty)$.

Our adaptation differs from \citet{Zhong2026}, who evaluate each posterior KDE
at its own fitting samples and estimate the prior entropy from
prior-predictive samples. We instead cross-fit the posterior KDEs and average
the prior log density over the posterior evaluation samples. The posterior sampler and
the bandwidth rule also differ, as specified in
Appendix~\ref{sec:conditional-fitting-controls}.

Diagnostics on both the parameters and the discrepancies assess the posterior
samples for each outcome. Outcomes that fail the diagnostics are flagged and
retained in~\eqref{eq:cross-fitted-nmc}, since discarding them would change the
outer expectation; their sampling error is then part of the estimator error.
Discrete or mixed discrepancies require probability-mass or
mixed-distribution estimators in place of the KDE, and vector-valued
discrepancies require joint density estimation, whose cost grows with
dimension.

\subsection{Conditional-likelihood estimation}
\label{sec:reverse-estimation}
\label{sec:likelihood-approximation}
\label{sec:variational-eig}

The symmetry of mutual information gives the alternative representation
\begin{equation}
 U_{\mathrm I}(\design)
 =\EE_{Z,Y|\design}\!\left[
 \log\!\left(\frac{\pdf_{Y|Z,\design}(Y|Z,\design)}
                   {\pdf_{Y|\design}(Y|\design)}\right)\right].
 \label{eq:reverse-information}
\end{equation}
This form requires a regular
conditional distribution of~$Y$ given~$Z$, but the discrepancy itself may be
continuous, discrete, or mixed. It may be attractive for
two reasons. First, the densities involved are densities of the learning data,
whose noise model is known. Gaussian learning noise, for example, yields smooth
and bounded densities in~$y$, even when the discrepancy density is unbounded or
discontinuous. Second, both densities are averages of the known learning likelihood,
\begin{equation}
 \pdf_{Y|Z,\design}(y|z,\design)
 =\EE_{\Param|Z=z}[\pdf(y|\Param,\design)],\qquad
 \pdf_{Y|\design}(y|\design)
 =\EE_{\Param}[\pdf(y|\Param,\design)],
 \label{eq:reverse-likelihood-identities}
\end{equation}
where the first expectation is over the prior distribution of the parameters
conditioned on their discrepancy. The first identity holds because $Z$ is a
function of~$\Param$, so that $Y$ is conditionally independent of~$Z$
given~$\Param$. \citet[Eqs.~(5) and~(7)]{Chakraborty2024}
write the reverse form as this ratio of likelihood averages but, targeting
implicit models, instead estimate the density ratio from samples generated by
approximate Bayesian computation. With an explicit learning likelihood, we approximate these densities from
forward simulations without finding inverse branches of the discrepancy map.

\paragraph{Learning-data marginal}
The denominator of~\eqref{eq:reverse-information} is the evidence of each
learning outcome. From the second identity
in~\eqref{eq:reverse-likelihood-identities}, it averages the learning
likelihood over the prior. A separate marginal bank of $N_0$ prior samples
approximates it by
\begin{equation}
 r_\design(y)=\frac1{N_0}\sum_{\ell=1}^{N_0}
                 \pdf(y|\param_\ell^{\,0},\design)
 \approx\pdf_{Y|\design}(y|\design).
 \label{eq:forward-marginal-mixture}
\end{equation}
The same bank is used for every evaluation outcome, as in the sample reuse
of~\citet[Section~2.3]{Huan2013}, although here it is kept independent of the
evaluation samples. Its prior samples can also be
reused across designs, whereas the likelihoods, and hence~$r_\design$, are
recomputed for each design. The bank can instead be generated by randomized
quasi-Monte Carlo, for example with scrambled Sobol points mapped through the
prior distribution. Each point still follows the prior, so that $r_\design(y)$
remains unbiased, but the points are spread more evenly than independent
samples, and the integration error decreases faster for smooth
likelihoods~\citep[Sections~2.9 and~2.10]{Dick2013}. In either case,
$r_\design$ is a normalized mixture of learning likelihoods. Within one
randomized quasi-Monte Carlo bank, however, the points are not mutually
independent. The integration error is therefore assessed
across independently randomized banks. In
low dimensions, deterministic quadrature can also be used, with its error
assessed by refinement.

\paragraph{Conditional-likelihood bound}

We next consider the conditional likelihood. Let
$v_\phi(y|z,\design)$ approximate $\pdf(y|z,\design)$ as a normalized density with parameters~$\phi$, defined
with respect to the same dominating measure as the learning likelihood and
positive almost surely under the joint law of~$(Z,Y)$. Provided the log
expectations are finite, the Barber--Agakov (BA) bound~\citep{Barber2003}
gives
\begin{align}
 B_{\mathrm I}(\design,\phi)
 &=\EE_{Z,Y|\design}\!\left[
   \log\!\left(\frac{v_\phi(Y|Z,\design)}
                     {\pdf_{Y|\design}(Y|\design)}\right)\right],
 \label{eq:ba-bound}\\
 U_{\mathrm I}(\design)-B_{\mathrm I}(\design,\phi)
 &=\EE_Z\!\left[
   \DKL\!\left(\pdf_{Y|Z,\design}(\cdot|Z,\design)
                      \,\|\,v_\phi(\cdot|Z,\design)\right)\right]\geq0.
 \label{eq:ba-gap}
\end{align}
Thus, with the exact marginal, $B_{\mathrm I}$ is a lower bound on the EIG, and the gap is the expected
KL divergence between the true and approximate conditional densities. The gap
vanishes only when $v_\phi$ equals the true conditional density, so increasing
$B_{\mathrm I}$ over~$\phi$ tightens the bound toward the EIG. Because the
denominator does not depend on~$\phi$, this maximization is equivalent to
maximizing the expected conditional log likelihood
$\EE[\log v_\phi(Y|Z,\design)]$. This density-fitting objective requires only
simulated pairs~$(z,y)$, and neither the marginal density nor the EIG.

The bound also applies in the opposite orientation, with a variational
approximation of the posterior. \citet{Foster2019} and \citet{Dong2025} fit
parameter posteriors, the latter with normalizing flows, and \citet{Shen2025}
and \citet{Cheng2026} fit posteriors of QoIs. 
That orientation also requires
the prior density of the QoI, here the pushforward of the prior through the
discrepancy map, and, as with the learning-data marginal
in~\eqref{eq:ba-bound}, its lower-bound guarantee assumes that this density is
known exactly~\citep{Cheng2026}. Its entropy term is constant across designs and can be omitted when only
the ranking of designs is needed~\citep{Shen2025}, but not when the EIG itself is
required.

The following kernel and variational approximations use the conditional
log-likelihood criterion.

\paragraph{Likelihood-kernel estimator}
We approximate the first average in~\eqref{eq:reverse-likelihood-identities}
using a training bank of $N_{\mathrm{fit}}$
independent prior samples~$\param_j$ and their discrepancies~$z_j$. These do
not depend on the design, so the same training bank can be reused at every design,
with only the learning likelihoods of its samples recomputed. The approximation
is a $k$-nearest-neighbor average over the training samples whose
discrepancies are closest to~$z$. Nearest neighbors depend on how the
discrepancy is represented, for example as $z$ or~$\sqrt z$, whereas the EIG
does not (Proposition~\ref{prop:discrepancy-invariance}). For scalar
continuous discrepancies, we therefore measure distances between the empirical
ranks~$\rho$ of the training discrepancies, which strictly monotone
transformations leave unchanged, and interpolate linearly between them for new
values. Let $\mathcal N_k(z)$ index the $k$ training values whose ranks are
nearest to~$\rho(z)$. The
likelihood-kernel estimate of the conditional density is
\begin{equation}
 \widehat\pdf_k(y|z,\design)
 =\sum_{j\in\mathcal N_k(z)}\omega_j(z)\pdf(y|\param_j,\design),
 \label{eq:conditional-likelihood-mixture}
\end{equation}
with nonnegative weights that sum to one and depend only on the discrepancy.
The estimate is a normalized density in~$y$; for
Gaussian learning noise it is a Gaussian mixture centered at the learning-model
responses, with the specified noise covariance. We select~$k$ by maximizing the
log likelihood on an independent tuning sample, a criterion justified by the
variational bound above.

\paragraph{Mixture with the marginal}
A local kernel fit can assign too little probability to learning outcomes far
from the responses of its neighbors.
We therefore also consider the normalized mixture
\begin{equation}
 \widehat\pdf_{k,\alpha}(y|z,\design)
 =(1-\alpha)\widehat\pdf_k(y|z,\design)+\alpha r_\design(y),
 \qquad 0\leq\alpha\leq1,
 \label{eq:conditional-marginal-mixture}
\end{equation}
where the tuning sample selects~$\alpha$ after~$k$. Since
$\widehat\pdf_{k,\alpha}(y|z,\design)\geq\alpha r_\design(y)$, each term of the
estimate of~\eqref{eq:reverse-information} is bounded below by~$\log\alpha$, so that a few outcomes with
nearly zero kernel density cannot dominate the average. Defensive mixtures in
importance sampling bound the importance weights in the same
way~\citep{Hesterberg1995}. A fixed positive weight, however, adds an
approximation error that does not go away as~$N_{\mathrm{fit}}$ increases.

Explicitly, the kernel tuning loss is the negative log likelihood
on $N_{\mathrm{tune}}$ independent tuning pairs,
\begin{equation}
 \mathcal L_{\mathrm{ker}}(k,\alpha)
 =-\frac{1}{N_{\mathrm{tune}}}\sum_{i=1}^{N_{\mathrm{tune}}}
 \log\widehat\pdf_{k,\alpha}
 \bigl(y_i^{\mathrm{tune}}\mid z_i^{\mathrm{tune}},\design\bigr).
\label{eq:kernel-fitting-loss}
\end{equation}
We minimize $\mathcal L_{\mathrm{ker}}(k,0)$ over $k$, then
$\mathcal L_{\mathrm{ker}}(\widehat k,\alpha)$ over $\alpha$.

\paragraph{Variational conditional-density estimation}

Alternatively, we can introduce a variational approximation
$v_\phi(y|z,\design)$ and learn the conditional density directly from simulated
pairs instead of using a local kernel approximation. We use a Gaussian
mixture whose weights, means, and scales are outputs of a neural network
with input $z$, a mixture density network~\citep{Bishop1994}, as
\citet{Shen2025} use for posteriors of parameters and QoIs.

Training data come from joint simulation by first drawing~$\param\sim\pdf_\Param$,
then computing~$z(\param)$, and finally drawing~$y\sim\pdf(\cdot|\param,\design)$.
As for the kernel estimator, the parameter samples and their
discrepancies do not depend on the design, whereas the learning data are
simulated for each design. We maximize the conditional log likelihood over the network parameters~$\phi$.
Equivalently, for simulated pairs $\mathcal D$, we use the negative
log-likelihood loss
\begin{equation}
 \mathcal L_{\mathrm{var}}(\phi;\mathcal D)
 =-\frac{1}{|\mathcal D|}\sum_{(z,y)\in\mathcal D}
       \log v_\phi(y|z,\design).
\label{eq:variational-fitting-loss}
\end{equation}
We minimize this loss on the training pairs and retain the epoch
with the lowest loss on the tuning pairs.
Independent training, tuning, and evaluation samples
separate fitting, model selection, and utility estimation. Other conditional families,
such as normalizing flows~\citep{Dong2025} or moment-matched exponential
families~\citep{Dahlke2023}, can replace the Gaussian mixture.

\paragraph{Error decomposition}
In practice, both the conditional and the marginal densities are approximated.
For fixed normalized conditional and marginal fits~$v=v_\phi$ and
$r_\design$ with finite log expectations,
\begin{equation}
\begin{split}
 \EE_{Z,Y|\design}\!\left[
 \log\!\left(\frac{v(Y|Z,\design)}{r_\design(Y)}\right)\right]
 ={}&U_{\mathrm I}(\design)
 -\EE_Z\!\left[\DKL\!\left(
     \pdf_{Y|Z,\design}(\cdot|Z,\design)\,\|\,v(\cdot|Z,\design)
                       \right)\right]\\
 &+\DKL\!\left(\pdf_{Y|\design}(\cdot|\design)\,\|\,r_\design\right).
\end{split}
\label{eq:conditional-marginal-error}
\end{equation}
This identity combines the conditional and marginal approximations, which, with the other density exact, give population lower and upper bounds,
respectively~\citep{Foster2019,Poole2019}. It shows that conditional error
lowers the estimate while marginal error raises it, so that the two
can cancel and conceal inaccurate fits. We therefore refine them separately.

\medskip
Algorithm~\ref{alg:ba_v1} summarizes the forward-simulation estimators for a
fixed reference.

\begin{algorithm}[tb]
\caption{Forward-simulation EIG estimate for a fixed validation reference}
\label{alg:ba_v1}
\begin{algorithmic}[1]
\Require Design~$\design$; prior, likelihood, and discrepancy map; independent
 training, tuning, marginal, and evaluation sample sizes
\State Independently simulate training and tuning triples $(\param,z(\param),y)$.
\State Fit~\eqref{eq:conditional-likelihood-mixture} or~$v_\phi$ using the training triples.
\State Generate an independent marginal bank and form~$r_\design$
 using~\eqref{eq:forward-marginal-mixture}.
\State Select the neighborhood size, mixture weight, or variational fit by
 conditional log likelihood on the tuning sample.
\State Generate $N_{\mathrm{eval}}$ independent evaluation pairs~$(z_i,y_i)$.
\State Compute
 $\widehat U_{\mathrm I}=N_{\mathrm{eval}}^{-1}
 \sum_i\log[v(y_i|z_i,\design)/r_\design(y_i)]$,
 where~$v$ is the retained conditional fit.
\State \Return $\widehat U_{\mathrm I}$, its evaluation error, and diagnostics
 for fitting and marginal integration.
\end{algorithmic}
\end{algorithm}

\subsection{Prospective validation references (Version~II)}
\label{sec:version-ii-computation}

Version~II integrates over the product law of
Section~\ref{sec:version-ii}, with density
$\pdf_W(w)\,\pdf_\Param(\param)\,\pdf(y|\param,\design)$. We draw $N_W$
independent validation datasets~$w_m\sim\pdf_W$, independently of the learning
simulations, so that independent parameters generate the validation and the
learning data. Each dataset~$w_m$ defines a reference scenario
(Section~\ref{sec:version-ii}). The reference enters only through the discrepancy map, so the banks of
Sections~\ref{sec:posterior-mc}--\ref{sec:variational-eig}, with their model
outputs, learning data, posterior samples, and learning marginal, are the same
in every scenario. At each design, they are generated once and reused across
all reference scenarios. For each scenario, we recompute only
the discrepancies on these banks, fit and evaluate the corresponding
discrepancy or conditional densities, and retain the utility and its
diagnostics. The Version~II estimate is then
\begin{equation}
 \widehat U_{\mathrm{II}}(\design)
 =\frac1{N_W}\sum_{m=1}^{N_W}\widehat U_{\mathrm I}(\design;w_m).
 \label{eq:version-ii-mc}
\end{equation}
Repeating the calculation with independent banks assesses both the integration
over reference scenarios and that over learning outcomes.

\subsection{Sources of numerical error}
\label{sec:numerical-error}

The estimators above involve approximations in discrepancy
evaluation, posterior sampling, density fitting, marginal integration, and
Monte Carlo averaging. To verify the numerical results, we refine these approximations separately and
compare with benchmark calculations where they are available. 

Common random numbers improve paired comparisons between designs when they
make the estimates positively correlated, which reduces the variance of their
differences. Reuse across reference scenarios,
however, also creates dependence, and treating all scenario--learning pairs as
independent can understate the uncertainty. We assess these effects through
independent repetitions and separate refinements of the reference and learning
integrations. Where exact or independently refined
utilities exist, we compare the estimates with them. Otherwise, we compare the
estimators with one another.
\section{Numerical experiments}
\label{sec:numerical-experiments}

We now examine the proposed objectives and estimators on four examples,
summarized in Table~\ref{tab:examples}. The examples address two questions.
First, why does the validation (goal-oriented) EIG select a different learning experiment from
the parameter (non-goal-oriented) EIG, and what do the two designs do to the posteriors of the
parameters and of the discrepancy? Second, how accurately, and at what cost, do
the estimators of Section~\ref{Methods} compute the validation EIG? The
linear-Gaussian example focuses on the first question using closed-form expressions. In the
mean-and-variance example, the parameter EIG is constant across the candidate
designs, whereas the validation EIG has a unique optimum that depends on the
discrepancy measure. When the prior is changed so that the parameter EIG has a
unique optimum, the validation optimum still differs from it for most
references and moves as the reference changes. The thermal
example repeats these comparisons for a nonlinear physical model, with fixed (Version~I)
and prospective (Version~II) references. The ten-parameter example tests the
estimators in higher parameter and design dimensions, and a replicated
linear-Gaussian example tests them with vector learning observations. In all examples, the validation data are held out of
parameter inference.

\begin{table}[tb]
\centering
\caption{Overview of the numerical examples. Here $p$ and $d$ are the
parameter and design dimensions; each example uses a single scalar learning
observation, except the replicated linear-Gaussian study of
Section~\ref{sec:vector-observations} that has vector learning observations.}
\label{tab:examples}
\small
\begin{tabular}{L{2.5cm}ccL{1.8cm}L{2.1cm}L{4.3cm}}
\toprule
Example & $p$ & $d$ & Design candidates & Discrepancies & Purpose\\
\midrule
Linear-Gaussian (Section~\ref{sec:linear-gaussian-experiment})
 & 2 & 1 & 9 angles & Signed mean, KL
 & Why parameter and validation designs differ, in closed form\\[2pt]
Mean and variance (Section~\ref{sec:mean-variance-experiment})
 & 2 & 1 & 9 angles & KL, area, Kolmogorov
 & Discrepancy and reference decide the design\\[2pt]
Thermal (Section~\ref{sec:thermal-experiment})
 & 2 & 2 & $3\times3$ grid & KL
 & Nonlinear physical model; fixed and prospective references\\[2pt]
Ten-parameter (Section~\ref{sec:ten-dimensional-experiment})
 & 10 & 10 & 10 points & KL
 & Estimator agreement in higher dimensions\\
\bottomrule
\end{tabular}
\end{table}

\subsection{Comparison protocol}
\label{sec:experiment-comparisons}

\paragraph{Assessment targets}
All numerical assessments target the exact Bayesian quantities implied by the
stated prior, learning model, and reference. Estimated EIGs are compared with
exact or independently refined EIGs, and selected designs with the exact
optimum on the candidate set. On a finite design candidate set~$\designset_N$, selecting
$\widehat\design$ instead of the true optimum costs
\begin{equation}
 \Delta U(\widehat\design)
 =\max_{\design\in\designset_N}U_{\mathrm{exact}}(\design)
                  -U_{\mathrm{exact}}(\widehat\design),
 \label{eq:design-selection-loss}
\end{equation}
where $U_{\mathrm{exact}}$ is the exact or independently refined EIG. In the
ten-parameter example, no exact EIG is available, and we instead assess
estimator differences and refinement. 

\paragraph{Design objectives}
Within each example, all objectives share the same prior, learning model,
candidate set, and scalar learning observation. We compare the validation EIG
with the parameter EIG $\mathcal I(\Param;Y|\design)$ and the predictive EIG
$\mathcal I(V;Y|\design)$. The predictive target~$V$ specifies the predicted
validation distribution. It is $F(\Param)$ when the Gaussian variance is fixed,
and $(\mu_\Param,\log\sigma_\Param)$ when both the mean and the variance are
uncertain. We also evaluate each optimal design under the other objectives, so
that the information each design provides about the parameters and about the
discrepancy can be compared directly.

\paragraph{Posterior assessment}
To show what the designs do, we display exact posteriors of the parameters and
of the discrepancy, computed in closed form or by quadrature on fine grids. The
learning outcomes are drawn from the prior predictive distribution with a fixed
seed, and the same parameter and noise draws are used at every design.

\paragraph{Estimators}
We compare the posterior Monte Carlo estimator
(Section~\ref{sec:posterior-mc}) with the two forward-simulation estimators.
For the likelihood-kernel estimator (Section~\ref{sec:reverse-estimation}), we
report versions without and with the marginal
mixture~\eqref{eq:conditional-marginal-mixture}, called the kernel and the
kernel mixture below. The BA estimator (Section~\ref{sec:variational-eig})
uses a conditional Gaussian mixture. As noted in Section~\ref{sec:posterior-mc}, we apply the posterior estimator to
both~$Z$ and~$\sqrt Z$, which have the same exact EIG
(Proposition~\ref{prop:discrepancy-invariance}). Three independent repetitions use separate training, tuning,
marginal, and evaluation random samples. Draws are shared across designs, and each smaller budget uses the first samples of the larger one, so
that comparisons between designs and between budgets are paired.
Appendix~\ref{sec:conditional-fitting-controls} gives the fitting rules,
budgets, and diagnostics. 

\subsection{Linear-Gaussian example}
\label{sec:linear-gaussian-experiment}

We begin with a linear-Gaussian example in which all information quantities
are available in closed form, which allows us to separate parameter,
predictive, and discrepancy information. Let $\Param\sim\Normal(0,C_0)$ with
$C_0=\operatorname{diag}(1,0.5)$, and let the design be an angle
$\design\in[0,\pi/2]$. The scalar learning observation is
\begin{equation}
 Y=a(\design)^\top\Param+\learnnoise,
 \qquad a(\design)=(\cos\design,\sin\design)^\top,
 \qquad \learnnoise\sim\Normal(0,0.3^2),
 \label{eq:linear-gaussian-learning}
\end{equation}
so that the design selects which linear combination of the parameters is
measured. The predicted validation distribution is
$\Normal(b^\top\param,\sigma_{\mathrm v}^2)$ with $b=(1,0.4)^\top$ and
$\sigma_{\mathrm v}=0.5$, and the reference is $\Normal(0,0.5^2)$. The signed
discrepancy $Z_{\mathrm s}=b^\top\Param-\mu_{\mathrm{ref}}$ has the exact EIG values
\begin{equation}
 U_\Param(\design)=\frac12\log\frac{\det C_0}{\det C_\design},
 \qquad
 U_{Z_{\mathrm s}}(\design)
 =\frac12\log\frac{b^\top C_0b}{b^\top C_\design b},
 \label{eq:linear-gaussian-exact-information}
\end{equation}
where 
$C_\design=(C_0^{-1}+a(\design)a(\design)^\top/0.3^2)^{-1}$ is the posterior
covariance of the parameters, which does not depend on~$y$. In this case, the predictive and
signed-discrepancy EIGs coincide. The Gaussian KL discrepancy, in contrast,
removes the sign of the deviation,
\begin{equation}
 Z_{\mathrm{KL}}
 =\frac{(b^\top\Param-\mu_{\mathrm{ref}})^2}
             {2\sigma_{\mathrm v}^2}.
 \label{eq:linear-gaussian-squared-score}
\end{equation}
Its EIG is computed by quadrature over the two signed deviations
(Appendix~\ref{sec:gaussian-posterior-controls}). Since the area and
Kolmogorov discrepancies of these equal-variance Gaussians are bijections
of~$Z_{\mathrm{KL}}$, they share the same EIG
by Proposition~\ref{prop:discrepancy-invariance}.

\begin{figure}[tb]
\centering
\includegraphics[width=\linewidth]{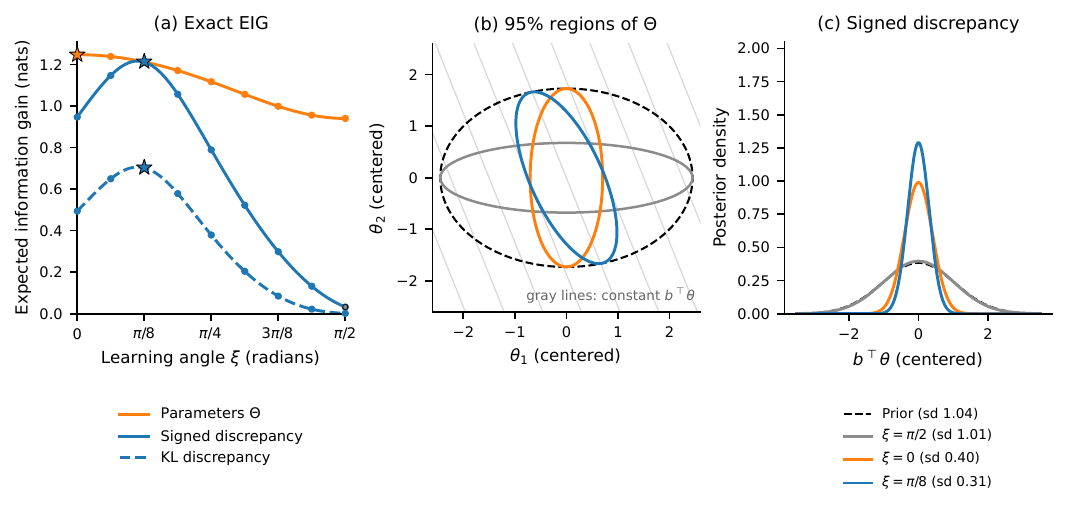}
\caption{Linear-Gaussian example. The parameter and validation objectives
reward shrinking different posteriors. (a)~Exact EIG of the parameters and of
the signed and KL discrepancies; stars mark the optima among the nine
candidate angles (dots), and the gray circle marks $\design=\pi/2$. (b)~Prior and posterior $95\%$ regions of~$\Param$ at
the parameter optimum $\design=0$ (orange), the validation optimum
$\design=\pi/8$ (blue), and $\design=\pi/2$ (gray), with gray lines of
constant $b^\top\param$. (c)~Prior and posterior densities of the signed
discrepancy at the same designs. The posterior covariance does not depend on
the learning outcome $y$, so (b) and (c) hold for every outcome and are shown
centered at the posterior mean.}
\label{fig:linear-gaussian-mechanism}
\end{figure}

On nine equally spaced angles, the parameter EIG selects $\design=0$, whereas
the predictive, signed, and KL EIGs all select $\design=\pi/8$
(Figure~\ref{fig:linear-gaussian-mechanism}a). The parameter EIG favors
measuring~$\Theta_1$, the direction of largest prior variance. The validation
prediction, however, depends on the combination
$b^\top\Param=\Theta_1+0.4\,\Theta_2$, and the validation objectives tilt the
measurement toward it. Evaluating each design under both objectives makes the
trade explicit. The parameter optimum provides $1.247$ nats about~$\Param$ but
$0.947$ nats about the signed discrepancy, whereas the validation optimum
provides $1.212$ nats about both. At this design, the discrepancy information
nearly equals the parameter information, which is its upper bound
by~\eqref{eq:information-ordering}. Giving up $0.035$ nats of parameter
information thus gains $0.265$ nats about the discrepancy, and the KL EIG
increases from $0.494$ to $0.702$ nats. At $\design=\pi/2$, the observation
still provides $0.940$ nats about~$\Param$ but only $0.032$ nats about the
signed discrepancy.

Figure~\ref{fig:linear-gaussian-mechanism}b shows why. The parameter optimum (orange)
narrows the posterior of~$\Theta_1$ the most, but its posterior region crosses
more lines of constant $b^\top\param$ than that of the validation optimum (blue), which
is narrowest across these lines. The design at $\pi/2$ (gray) narrows only~$\Theta_2$, and its region spans nearly the same range of $b^\top\param$ as the
prior. The posterior standard deviation of the signed discrepancy is therefore
$0.40$ at the parameter optimum, $0.31$ at the validation optimum, and $1.01$
at $\pi/2$, compared with $1.04$ under the prior
(Figure~\ref{fig:linear-gaussian-mechanism}c). We also checked the
kernel and BA estimators at the candidate angles $0$ and~$\pi/2$ and at the
intermediate angle $0.5$, with 65,536 training pairs and the exact learning
marginal. Their estimates differ from the exact EIG by at most $0.0062$ nats.
Their conditional KL gaps, averaged over the three angles and three
repetitions, are at most $0.0021$ nats
(Appendix~\ref{sec:gaussian-posterior-controls}).

\subsection{Validation distribution with uncertain mean and variance}
\label{sec:mean-variance-experiment}

In the previous example, the KL, area, and Kolmogorov discrepancies were
bijectively related and therefore carried the same information. To allow different discrepancies to
retain different information, we now let both the mean and the variance of
the predicted validation distribution be uncertain. We set
$\Param=(\Theta_1,\Theta_2)^\top\sim\Normal(0,I_2)$, use the same angular
learning model~\eqref{eq:linear-gaussian-learning}, and take
\begin{equation}
 q_\param=\Normal\!\left(\param_1,\exp(\param_2)\right),
 \qquad \mu_\param=\param_1,
 \qquad \log\sigma_\param=\tfrac12\param_2,
 \label{eq:mean-variance-candidate}
\end{equation}
where the second argument of~$\Normal$ is the variance, together with the
reference $\Normal(0,1)$. The learning observation at angle~$\design$ thus
measures $\cos\design$ times the mean parameter plus $\sin\design$
times the log-variance parameter. Since the predictive target
$V=(\Theta_1,\Theta_2/2)$ is an invertible function of~$\Param$, and the prior
is isotropic, the parameter and predictive EIGs both equal
$\tfrac12\log(1+0.3^{-2})=1.247$ nats at every angle. Every candidate is
therefore optimal for parameter and predictive design, and only the validation objective ranks these equally informative directions.

\begin{figure}[tb]
\centering
\includegraphics[width=\linewidth]{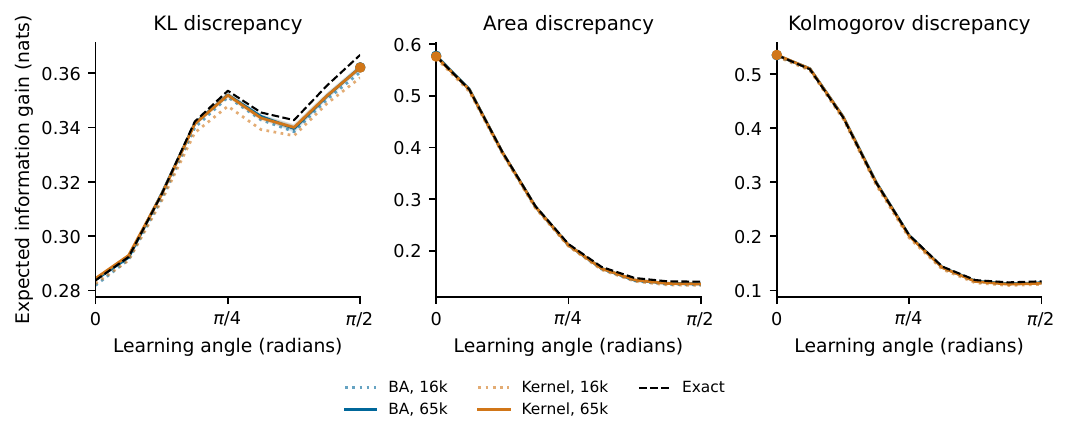}
\caption{Mean-and-variance example. The validation discrepancy selects
different learning directions among equally parameter-informative designs. The
KL EIG is maximized at $\pi/2$ (learning the variance), whereas the area and
Kolmogorov EIGs are maximized at $0$ (learning the mean). Dotted and solid
curves use 16,384 and 65,536 training pairs, with 4,096 tuning and 131,072
evaluation pairs and an exact learning marginal. Curves average three
independent fits, and shading spans one standard error across repetitions.
Dashed curves give the exact EIGs, from quadrature for the KL discrepancy and from Monte Carlo integration for the other two. The parameter and
predictive EIGs equal $1.247$ nats at every angle.}
\label{fig:mean-variance-objectives}
\end{figure}

\paragraph{Different discrepancies, different designs}
The KL objective, computed by coarea integration (deterministic quadrature over
the level sets of the discrepancy)~\citep{Federer1959},
\citep[Section~3.4]{Evans2015}, is smallest at $\design=0$ ($0.284$ nats) and
largest at $\design=\pi/2$ ($0.367$ nats). A separate integration method
agrees to within $5.6\times10^{-5}$ nats. The area and Kolmogorov
objectives instead select $\design=0$
(Figure~\ref{fig:mean-variance-objectives}). The KL discrepancy thus favors
learning the predicted variance, whereas the two distribution distances favor
learning its mean. The design $\design=0$ chosen by the area and Kolmogorov
objectives provides $0.284$ nats of KL information, $23\%$ less than the KL
optimum. A separate Monte Carlo integration gives the area and Kolmogorov EIGs to within
about $0.001$ nats. Both are largest at $\design=0$, with $0.576$ and $0.535$
nats, and fall to about $0.14$ and $0.12$ nats near $\design=\pi/2$. The kernel
and BA estimators recover all three choices at both tested budgets, with root-mean-square errors (RMSEs) of at most $0.0053$ nats for each
discrepancy.

\paragraph{Dependence on the validation reference}
The reference alone can also change the selected design. Changing the prior
covariance to $\operatorname{diag}(1.21,1)$ breaks the tie, so that the
parameter and predictive EIGs have the unique maximizer $\design=0$. We
retain the learning model and the nine angles, and prescribe, before any
fitting, the nine references formed by all combinations of means $\{0,1,2\}$
and standard deviations $\{0.5,1,2\}$. Independent quadrature gives the KL objectives, and Appendix~\ref{sec:reference-grid-controls} gives the
details.

\begin{figure}[tb]
\centering
\includegraphics[width=0.68\linewidth]{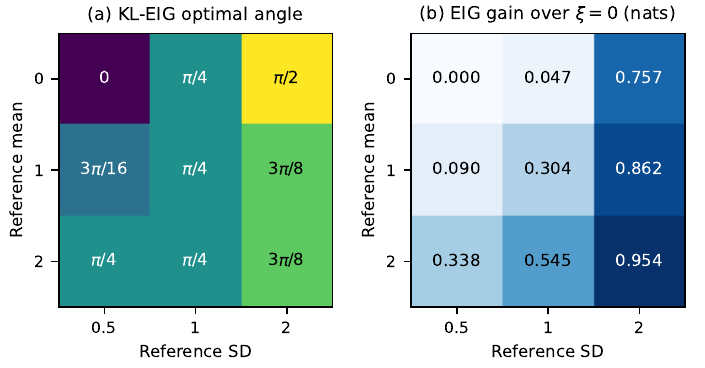}
\caption{Mean-and-variance example with prior covariance
$\operatorname{diag}(1.21,1)$. The validation reference changes the learning
direction that maximizes the KL EIG. Each cell corresponds to one of the nine
Gaussian references. (a)~KL-EIG maximizer over the nine angles. (b)~Its EIG
gain over $\design=0$, the unique parameter and predictive optimum, from independently refined quadrature.}
\label{fig:validation-reference-grid}
\end{figure}

For a reference with mean zero, increasing its standard deviation from $0.5$
to $1$ and then $2$ moves the selected angle from $0$ to $\pi/4$
and then $\pi/2$ (Figure~\ref{fig:validation-reference-grid}). Eight of the
nine references select a design different from the parameter and predictive
optimum, gaining between $0.047$ and $0.954$ nats of validation information;
only the reference with mean zero and standard deviation $0.5$ retains that
optimum. Since both forward models are fixed, these changes arise entirely from
the reference, which alters the parameter combinations that govern the
discrepancy. Heuristically, the reference variance multiplies
$\exp(-\param_2)$ in the KL discrepancy~\eqref{eq:mean-variance-reference-grid-score},
so a wider reference makes the discrepancy more sensitive to the
log-variance parameter~$\param_2$, and the selected angle rotates toward
$\pi/2$, where the learning observation measures $\param_2$ only. BA recovers
the exact maximizer in all 27 comparisons (nine references and three
repetitions) at each training count. The kernel recovers it in 23 of 27
comparisons with 4,096 training pairs and in 25 of 27 with 16,384, and each
miss selects an angle adjacent to the exact maximizer, with mean selection
losses of $0.00032$ and $0.00007$ nats.

\subsection{Thermal example with fixed and prospective references}
\label{sec:thermal-experiment}

Our next example designs a cooling experiment to learn material properties
for a prescribed heating assessment. The uncertain parameters are
$\Param=(k,c_{\mathrm v})$, the thermal conductivity~$k$
($\mathrm{W\,m^{-1}\,{}^\circ C^{-1}}$) and the volumetric heat
capacity~$c_{\mathrm v}$ ($\mathrm{J\,m^{-3}\,{}^\circ C^{-1}}$), with
independent priors $k\sim\Normal(0.06187,0.00923^2)$ and
$c_{\mathrm v}\sim\Normal(402250,39511^2)$, each truncated to positive values.
These are the normal fits of~\citet{Ferson2008} to the medium-level material
characterization data of the thermal challenge problem~\citep{Dowding2008a},
which we use as prior uncertainty about the properties rather than as
specimen-to-specimen variability in this demonstration. The validation model is the surface
temperature of a heated slab from the same problem,
\begin{equation}
 F(\param)=25+\frac{qL_{\mathrm v}}{k}
 \left[\frac{\alpha t_{\mathrm v}}{L_{\mathrm v}^2}+\frac13
 -\frac{2}{\pi^2}\sum_{m=1}^{6}\frac1{m^2}
 \exp\!\left(-\frac{m^2\pi^2\alpha t_{\mathrm v}}{L_{\mathrm v}^2}\right)\right],
 \qquad \alpha=\frac{k}{c_{\mathrm v}},
 \label{validation_model_thermal}
\end{equation}
evaluated at the heated surface with heat flux $q=3000\,\mathrm{W\,m^{-2}}$,
thickness $L_{\mathrm v}=1.27\,\mathrm{cm}$, and time
$t_{\mathrm v}=1000\,\mathrm s$. The predicted validation distribution is
$\Normal(F(\param),10^2)$ in ${}^\circ$C, and the initial reference has mean
$F(0.05,400000)=869.48\,{}^\circ\mathrm C$ and the same variance. The
validation discrepancy is the KL discrepancy~\eqref{eq:kl-validity-index},
which for these equal-variance Gaussians is
$Z=(F(\Param)-\mu_{\mathrm{ref}})^2/200$, where $\mu_{\mathrm{ref}}$ is the
reference mean. We adopt the
model, the property statistics, and this configuration from these studies, but
not their experimental data. The reference is instead
centered on the verification value of~\citet[Table~2]{Dowding2008a}, computed
from the parameter $(0.05,400000)$, which allows the controlled shifts of the
reference considered below.

The learning experiment, which is not part of the challenge problem, measures
the temperature of a cooling slab, modeled by
\begin{equation}
 G(\param,\design)=25+(860-25)\exp(-t/\tau),
 \qquad \tau=\frac{c_{\mathrm v}L}{h+k/L},
 \qquad h=55\,\mathrm{W\,m^{-2}\,{}^\circ C^{-1}},
 \label{eq:learning_model3}
\end{equation}
with independent Gaussian learning error of standard deviation
$10\,{}^\circ\mathrm C$. The design $\design=(L,t)$ consists of the slab
thickness and the measurement time. Since each thickness cools on its own time
scale, the nine candidates combine $L\in\{2,10,50\}\,\mathrm{mm}$ with
measurement times of one quarter, one, and four times the nominal cooling time
$\tau_0(L)=\bar c_{\mathrm v}L/(h+\bar k/L)$, evaluated at the prior means
$\bar k$ and~$\bar c_{\mathrm v}$, so that the measurement times range from
$2.3$ to $1431\,\mathrm s$. The center,
$(10\,\mathrm{mm},65.7\,\mathrm s)$, is the nominal design. Because $F$
is monotone in the heat capacity, every EIG of this example can be computed by
deterministic quadrature (Appendix~\ref{sec:thermal-model-controls}). We refine
these calculations until they change by less than $10^{-4}$ nats and treat them
as exact.

\begin{figure}[tb]
\centering
\includegraphics[width=0.94\linewidth]{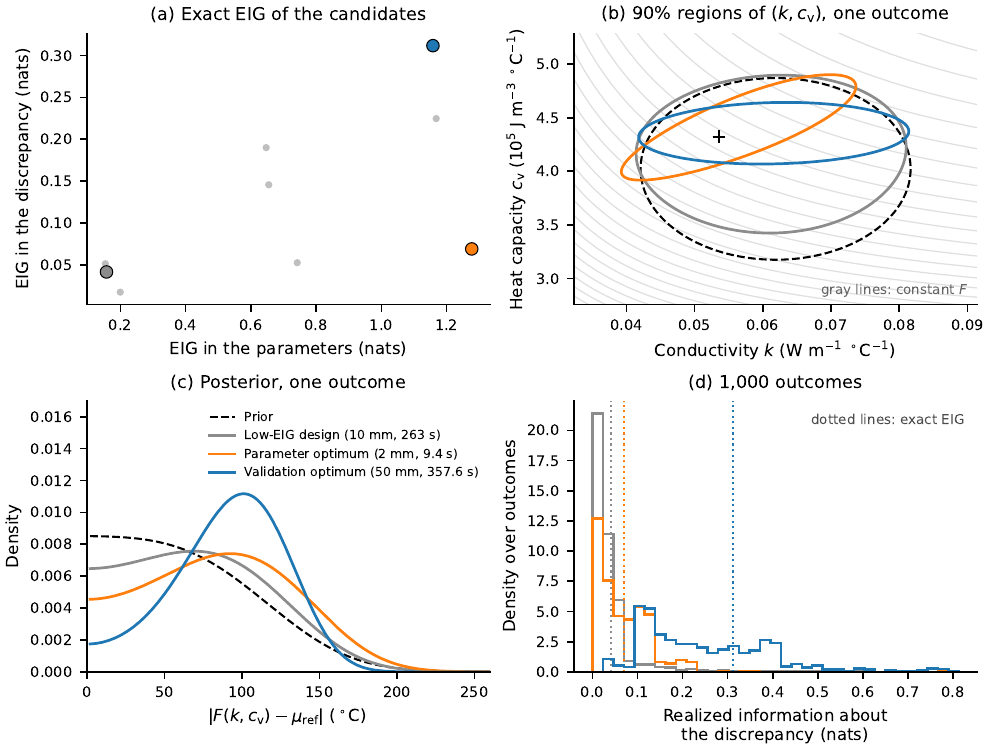}
\caption{Thermal example. The parameter-EIG and validation-EIG designs shrink
different posteriors. (a)~Exact EIG in the parameters and in the discrepancy
for the nine candidates; colored points mark the parameter optimum (orange),
the validation optimum (blue), and the low-EIG design
$(10\,\mathrm{mm},263\,\mathrm s)$ (gray). (b)~Prior and
posterior $90\%$ regions of $(k,c_{\mathrm v})$ for one prior-predictive outcome,
the one with the median difference in realized discrepancy information, with
gray lines of constant~$F$ and the generating parameter marked by a cross.
(c)~Prior and posterior densities of $|F-\mu_{\mathrm{ref}}|$, which determines
the KL discrepancy, for the same outcome.
(d)~Realized information about the discrepancy over 1,000 prior-predictive
outcomes, shared across designs; dotted lines mark the exact EIGs. All
posteriors are computed exactly on grids.}
\label{fig:thermal-mechanism}
\end{figure}

\paragraph{Fixed reference}
The parameter EIG selects the thinnest slab, $(2\,\mathrm{mm},9.4\,\mathrm s)$,
whereas the predictive EIG and the validation EIG select the thickest,
$(50\,\mathrm{mm},357.6\,\mathrm s)$. The parameter optimum provides
$1.277$ nats about the parameters but only $0.069$ nats about the
discrepancy, whereas the validation optimum provides $1.158$ and $0.312$ nats,
respectively (Figure~\ref{fig:thermal-mechanism}a). 
The physics explains the difference. A reading informs the parameters only
through the cooling time $\tau=c_{\mathrm v}L/(h+k/L)$, which compares the heat
stored in the slab with the rate at which it is lost through the surface,~$h$,
and by conduction through the slab,~$k/L$. In a thin slab, $k/L$ is comparable
to~$h$, so the reading informs a mixture of conductivity and heat capacity.
Because this mixture also varies with the uncertain conductivity, it varies
more under the prior than the heat capacity by itself. A reading of it therefore
carries more parameter information, which is why the parameter EIG favors the
thin slab. In a thick slab, $k/L$ is small compared with~$h$, so 
$\tau\approx c_{\mathrm v}L/h$ and the
reading depends mainly on~$c_{\mathrm v}$. The validation response also depends
mainly on~$c_{\mathrm v}$, because its dominant term
$qt_{\mathrm v}/(c_{\mathrm v}L_{\mathrm v})$ does not involve~$k$. The thick
slab therefore learns what the discrepancy depends on, whereas the mixture
learned by the thin slab leaves~$F$ largely uncertain
(Figure~\ref{fig:thermal-mechanism}b,c). The
validation optimum also gives more information about the discrepancy than the
parameter optimum for $96\%$ of individual prior-predictive outcomes
(Figure~\ref{fig:thermal-mechanism}d).
Timing is also important, as a design measured long after its cooling time, such as
$(10\,\mathrm{mm},263\,\mathrm s)$, finds the slab nearly at ambient
temperature and provides only $0.042$ nats about the discrepancy.

The forward-simulation estimators produce the same results. They select
the validation optimum in every repetition and budget, with estimates of
$0.306$ nats for the kernel mixture and $0.309$ nats for BA at the large
budget, compared with the exact $0.312$ nats. We also shift the reference mean
by $20$ and $50\,{}^\circ\mathrm C$, away from the predicted responses. The
validation optimum is unchanged, and its exact gain over the parameter optimum
increases from $0.243$ nats without a shift to $0.278$ and $0.323$ nats, which
the kernel mixture reproduces as $0.241$, $0.278$, and $0.324$ nats
(Appendix~\ref{sec:thermal-fixed-reference-controls}).

\paragraph{Prospective validation references}
We finally consider Version~II, in which the learning experiment is designed
before validation data are available. For each reference scenario, an
independent prior parameter generates 30 observations with mean
$F(\Param^{\mathrm v})$ and standard deviation $10\,{}^\circ\mathrm C$, and a
Gaussian reference is formed from their sample mean and unbiased sample
variance. Independent parameter and noise streams generate the learning
simulations. The reference variance adds a parameter-independent constant to
the KL discrepancy, so each scenario affects the EIG only through its reference
mean. The exact prospective EIG is therefore a one-dimensional average of exact
fixed-reference EIGs over the distribution of that mean. For comparison, we also design for a single representative reference, the
simplest alternative to averaging, which centers a Gaussian with standard
deviation $10\,{}^\circ\mathrm C$ on the response at the prior means,
$F(0.06187,402250)=817.51\,{}^\circ\mathrm C$.

\begin{figure}[tb]
\centering
\includegraphics[width=\linewidth]{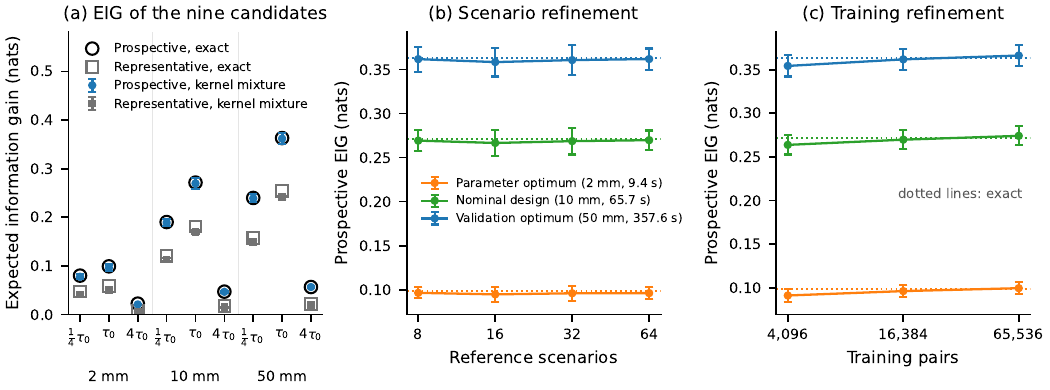}
\caption{Thermal example with prospective references. (a)~Prospective (Version~II)
and representative fixed-reference EIG of the nine candidates, exact
(open markers) and from the kernel mixture (filled markers, one standard error
across three repetitions), with 64 reference scenarios for the prospective EIG; candidates are grouped by
thickness, with measurement times relative to~$\tau_0$. (b)~Refinement of the
number of reference scenarios and (c)~of the training count at the parameter
optimum, the nominal (center) design, and the validation optimum. Dotted lines mark the
exact prospective EIGs.}
\label{fig:thermal-version2}
\end{figure}

Both treatments of the reference select $(50\,\mathrm{mm},357.6\,\mathrm s)$,
exactly and in every fitted repetition (Figure~\ref{fig:thermal-version2}). The
exact prospective EIG at this design is $0.363$ nats, and the kernel-mixture
estimates with 64
reference scenarios, averaged over three repetitions, lie within $0.003$ nats of the exact
values at all nine candidates.
The representative reference gives smaller values, $0.255$ nats at the
selected design. The KL discrepancy depends only on the distance
$|F-\mu_{\mathrm{ref}}|$, so it cannot tell whether the model over- or
underpredicts the reference. For a reference near the center of the predicted
responses, this sign carries much of what the learning data reveal about~$F$,
whereas the prospective references often lie off center, where the sign is
nearly determined. As the number of scenarios increases, the estimates are
stable, and as the training count increases, they approach the exact values
without changing the ordering of the designs. The two objectives
select the same design, so averaging over prospective references gives no
selection advantage in this example, but the prospective EIG is able to give the
information expected before the validation data are known.

\subsection{Estimator accuracy, scaling, and cost}
\label{sec:estimator-accuracy}

Table~\ref{tab:estimator-accuracy} compares the estimators with the exact EIG
at all nine candidates of the mean-and-variance and thermal examples. The
forward-simulation estimators have RMSEs below $0.011$ nats at every budget
and select the exact optimum in every repetition. In the mean-and-variance
example, their RMSEs change little with the training count, because much of the
error comes from the finite evaluation sample
(Appendix~\ref{sec:mean-variance-error-controls}). In the thermal example, their
estimates lie slightly below the exact values on average, as expected when the
conditional approximation error dominates (Section~\ref{sec:variational-eig}).
The posterior estimator is
considerably less accurate. Its errors depend strongly on the coordinate in
which the discrepancy density is estimated, and in the thermal example the raw
coordinate selects a suboptimal design in four of six comparisons, at a cost of
up to $0.27$ nats. Diagnostics flag more than $99\%$ of the MCMC outcomes in
both examples, but sampling is not the only source of error. With exact
Gaussian posterior draws at three angles in the mean-and-variance example, the
KDE RMSEs are still $1.53$ and $0.102$ nats for $Z$ and~$\sqrt Z$
(Appendix~\ref{sec:mean-variance-error-controls}).

\begin{table}[tb]
\centering
\caption{Error of the estimated validation EIG against the exact EIG, as the
RMSE in nats over nine designs and three repetitions, at the budgets of
Table~\ref{tab:numerical-budgets}; the posterior estimator is not run at the large
budget. ``Correct'' counts how often the design with the largest estimate is
the exact validation optimum among the nine candidates, out of three
repetitions at each budget (nine runs for the forward-simulation estimators and
six for the posterior estimator). Both examples use the KL discrepancy, with
the reference $\Normal(0,1)$ in the mean-and-variance example and the initial
reference of Section~\ref{sec:thermal-experiment} in the thermal example. The last column gives the learning-model runs per design and repetition
at the medium budget. For the posterior estimator, these include the likelihood
evaluations used to start the chains. In the thermal example, this count
varies slightly across designs and repetitions, from 783,721 to 786,300, and the
table gives the median.}
\label{tab:estimator-accuracy}
\small
\begin{tabular}{llrrrrr}
\toprule
Example & Estimator & Small & Medium & Large & Correct & Runs\\
\midrule
Mean and variance & Kernel & 0.0068 & 0.0066 & 0.0060 & 9/9 & 40,960\\
 & Kernel mixture & 0.0069 & 0.0065 & 0.0063 & 9/9 & 40,960\\
 & BA & 0.0061 & 0.0062 & 0.0067 & 9/9 & 40,960\\
 & MCMC, KDE of $Z$ & 9.66 & 2.04 & & 6/6 & 786,752\\
 & MCMC, KDE of $\sqrt Z$ & 0.594 & 0.197 & & 6/6 & 786,752\\
\midrule
Thermal & Kernel & 0.0105 & 0.0087 & 0.0084 & 9/9 & 40,960\\
 & Kernel mixture & 0.0103 & 0.0085 & 0.0081 & 9/9 & 40,960\\
 & BA & 0.0089 & 0.0075 & 0.0069 & 9/9 & 40,960\\
 & MCMC, KDE of $Z$ & 0.592 & 0.276 & & 2/6 & 784,487\\
 & MCMC, KDE of $\sqrt Z$ & 0.096 & 0.041 & & 5/6 & 784,487\\
\bottomrule
\end{tabular}
\end{table}

\paragraph{Cost}
At the medium budget, the posterior estimator uses about nineteen times as many
learning-model runs per design as the forward-simulation estimators, and the
difference in validation-model runs is larger. The forward-simulation
estimators evaluate the discrepancy on banks that do not depend on the design, so that $36,864$
validation-model runs are used for all designs, whereas the posterior estimator evaluates
it at $131,072$ new posterior samples for every design. The forward banks can also be
generated in parallel, whereas each MCMC chain is sequential. In these examples
the forward models are algebraic, so wall-clock times mainly reflect density
estimation and fitting rather than simulation; we instead report model runs, which dominate the cost when
each run is an expensive simulation.

\paragraph{Ten-parameter nonlinear example}
\label{sec:ten-dimensional-experiment}
To test estimator agreement in higher dimensions, we use a ten-dimensional
parameter and design space with a scalar KL discrepancy. Independent Gaussian
parameters enter nonlinear learning and validation responses, both with
Gaussian noise of standard deviation $0.1$;
Appendix~\ref{sec:ten-dimensional-controls} gives the full model formulas, the
prior, the reference, and the design bounds. The fixed candidate set contains
nine Latin-hypercube points and the midpoint of the design box. All
forward-simulation estimators select the same candidate at each budget, as does
the posterior estimator in both coordinates at the medium budget. At the selected
candidate, the large-budget BA estimate is $0.785\pm0.012$ nats (standard
errors across repetitions). Expanding the kernel's neighborhood search from 512
to 8,192 neighbors gives $0.779\pm0.012$ nats. Averaged over the ten candidates and three
repetitions, it also reduces the kernel-minus-BA difference from $-0.0353$ to
$-0.0071\pm0.0012$ nats
(Appendix~\ref{sec:ten-dimensional-controls}). Posterior sampling is
considerably harder in this example, with every main MCMC outcome flagged. With
no exact EIG, these comparisons leave the absolute error unknown.

\paragraph{Vector learning observations}
\label{sec:vector-observations}
To separate the dimension of the learning data from their informativeness, we
repeat the linear-Gaussian example with $n\in\{1,4,16,64\}$ replicate learning
observations, each of the form~\eqref{eq:linear-gaussian-learning} with
independent noise. The forward-simulation estimators receive either the vector
$Y\in\RR^n$ or its mean (Appendix~\ref{sec:vector-observation-settings}).
We use the signed and KL discrepancies at the nine angles of
Section~\ref{sec:linear-gaussian-experiment} and report the larger of their
RMSEs.
The mean is a sufficient statistic with noise standard deviation $0.3/\sqrt n$,
so both inputs have the exact EIG of the scalar example with this noise level.
Both inputs therefore become more informative as $n$ grows, but only the vector
grows in dimension, and comparing the two thus shows the effect of
dimension. The kernel estimates are identical for the two inputs, because the
kernel conditional and the marginal are both mixtures of the learning
likelihood. The vector and scalar likelihoods differ by a factor that does not
depend on~$\param$, which cancels in the ratio of the conditional to the
marginal. For both inputs, the kernel RMSE grows with informativeness, from about
$0.002$ nats at $n=1$ to $0.02$ nats at $n=64$, because fewer neighboring
samples have appreciable likelihood as the likelihood narrows. At $n=64$, the kernel mixture reduces this error to $0.010$ nats, about half that of the kernel.
For BA, dimension is the main driver rather than informativeness. Given the mean, its RMSEs stay below $0.008$ nats at every~$n$, but given the vector, they reach $0.11$ nats at $n=16$ and $1.25$ nats at $n=64$. With the vector, BA must also
learn the scatter of the replicates about their mean, which carries no
information about the discrepancy. With full component covariances, the vector
RMSEs fall to $0.035$ nats at $n=16$ and $0.21$ nats at $n=64$, about four and nine times the kernel RMSEs of $0.008$ and $0.022$ nats. Every estimator still selects the exact optimum in every
repetition, as the gap between the two best designs also grows with~$n$.

\section{Conclusions}
\label{sec:conclusions}

This paper presented a Bayesian goal-oriented optimal experimental design
method that selects experiments to reduce the parameter uncertainty obscuring
a model validation assessment. The method designs a learning experiment, whose
data inform the uncertain parameters, and treats the validation experiment as
prescribed. The validation data construct the reference against which the
model is compared but are held out of parameter inference, so the two
experiments are connected only through the shared parameters.

We defined the QoI as a user-chosen discrepancy between the model's predicted
distribution of the validation data and the reference, and we selected
learning designs that maximize the EIG in this QoI. We formulated design
objectives both for when the validation experiment has already been performed
(Version~I) and for when it has not (Version~II). In the latter case, the EIG
is averaged over references constructed from prior-predictive validation
datasets.

We considered three estimators of these objectives. The posterior Monte Carlo
estimator samples the parameter posterior for each simulated learning outcome
and estimates the density of the discrepancy. The likelihood-kernel and
variational BA estimators instead approximate the density of the learning data
conditioned on the discrepancy.

In the numerical studies with scalar learning data, these two
forward-simulation estimators were accurate against exact EIGs and selected the
exact optimal design in nearly every comparison. The posterior Monte Carlo
estimator was much less accurate and used many more model runs. The studies also yielded two main
findings. First, the validation goal can change the selected experiment,
because the parameter and validation objectives reward shrinking the posterior
in different ways. In the thermal study, the parameter EIG favored a thin slab
and the validation EIG a thick slab. The cooling of a thick slab informs the
heat capacity, which governs the validation response, and the thick slab gave
more than four times as much information about the discrepancy as the thin
one. In this study and the linear-Gaussian one,
the EIG in the predicted validation distribution selected the same design as
the validation EIG, so a design aimed at just the validation prediction would have made the same choice. 
Second, the discrepancy measure and the reference also affect the design. In the mean-and-variance study, the KL discrepancy favored learning the predicted variance and the area and Kolmogorov discrepancies its mean. Changing only the validation reference selected a design different from the parameter and predictive optimum in eight of nine cases. In the thermal study, however, averaging over prospective references selected the same design as a single representative reference.

The method has several limitations. The
EIG is computed under the assumed models, so an inadequate learning model can
bias the inferred parameters, and the validation assessment inherits this
bias. Formulations that represent this inadequacy, for example through a
model-inadequacy function~\citep{Kennedy2001}, could make the design less
dependent on the assumed model. The method also treats each reference as
exact once it is constructed, although the reference is estimated from finite
validation data and is therefore itself uncertain. Designing the validation
experiment, which we treated as prescribed, alone or jointly with the learning
experiment, is an important direction that could also reduce this
uncertainty. Additionally, the EIG counts information about the discrepancy
regardless of where it lies relative to an acceptance tolerance, and utilities
based on such a tolerance would target the acceptance decision directly.

On the computational side, the likelihood-kernel estimator relies on the ranks
of a scalar discrepancy, and both forward-simulation estimators evaluate the
learning likelihood. The kernel estimator builds its densities of the learning
data from this likelihood, so in the replicated linear-Gaussian study its
accuracy depended on how informative these data were rather than on their
dimension. The BA estimator instead fits a density in the space of the learning
data and became much less accurate as their dimension grew, even with full
component covariances. The numerical
examples used simulated data, one discrepancy at a time, and finite
design grids. The learning data were scalar outside the replicated study, and
the ten-parameter study had no exact EIG. Batch and sequential
designs with many learning observations, joint assessment of several
validation comparisons, implicit learning models, and continuous design
optimization therefore remain to be explored. Finally, even a fully resolved
discrepancy is only one part of validation. Accepting a model additionally
requires intended-use criteria, an assessment of the consequences of model
error, and consideration of other sources of uncertainty.

\appendix
\section{Additional numerical details and settings}
\label{sec:additional-controls}

\subsection{Shared settings and conditional-density fitting}
\label{sec:conditional-fitting-controls}

\paragraph{Posterior estimator}
For each learning outcome, four independent random-walk Metropolis chains
sample the posterior after a discarded warmup. Two chains fit a Gaussian KDE of
the posterior discrepancy density with Scott's bandwidth~\citep{Scott2015}, the other two
evaluate it, and the two pairs then swap roles. Outcomes whose convergence
measure~$\widehat R$ exceeds $1.01$ or whose effective sample size is below 100~\citep{Vehtari2021}
are flagged but kept in the results.

\paragraph{Forward-simulation estimators}
In the likelihood-kernel estimate~\eqref{eq:conditional-likelihood-mixture},
each neighbor~$z_j$ receives a Gaussian weight in the rank
distance~$|\rho(z_j)-\rho(z)|$, with bandwidth equal to half the largest distance
among the selected neighbors. The BA model is a mixture of 12 Gaussian
components whose weights, means, and standard deviations are given by a neural
network that takes the discrepancy as input, with two hidden layers of 32
units. It is trained
with Adam~\citep{Kingma2015} for at most 400 epochs, and we keep the epoch with the highest log
likelihood on the tuning sample.

\paragraph{Budgets}
Table~\ref{tab:numerical-budgets} lists the sample sizes of the larger
examples.

\begin{table}[tbh]
\centering
\caption{Sample sizes of the forward-simulation and posterior estimators, per
design and repetition. Each forward-simulation budget also uses 4,096 tuning
pairs and 16,384 evaluation pairs. Its validation-model evaluations do not
depend on the design, so one set is used for all designs. In the ten-parameter
example, the posterior warmup is twice as long as shown.}
\label{tab:numerical-budgets}
\begin{tabular}{lrrr}
\toprule
Forward-simulation estimators & Small & Medium & Large\\
\midrule
Training pairs & 4,096 & 16,384 & 65,536\\
Sobol points for the marginal & 1,024 & 4,096 & 16,384\\
Learning-model evaluations & 25,600 & 40,960 & 102,400\\
Validation-model evaluations & 24,576 & 36,864 & 86,016\\
\midrule
Posterior Monte Carlo estimator & Small & Medium & \\
\midrule
Learning outcomes & 32 & 64 & \\
Prior samples for density fitting & 4,096 & 16,384 & \\
Warmup iterations & 512 & 2,048 & \\
Draws per chain after warmup & 128 & 512 & \\
\bottomrule
\end{tabular}
\end{table}

\subsection{Linear-Gaussian settings and checks}
\label{sec:gaussian-posterior-controls}

The prior and posterior distributions of the KL
discrepancy~\eqref{eq:linear-gaussian-squared-score} are scaled noncentral
chi-square distributions, and the densities of~$Y$ needed for the EIG are known
in closed form. We compute the exact EIG by quadrature over the two signed
deviations that give each discrepancy value. The posterior regions and
densities in Figure~\ref{fig:linear-gaussian-mechanism} follow from the
posterior covariance~$C_\design$ in~\eqref{eq:linear-gaussian-exact-information}.

To check the kernel and BA estimators, we fit them at the angles $0$, $0.5$,
and $\pi/2$ in three repetitions and use the exact learning marginal, so that
the marginal adds no error. The conditional KL gap~\eqref{eq:ba-gap}, averaged
over the three angles and three repetitions, is at most $0.0037$ nats with
16,384 training pairs and at most $0.0021$ nats with 65,536, for both
discrepancies and both estimators.

\paragraph{Replicated learning observations}
\label{sec:vector-observation-settings}
The study of Section~\ref{sec:vector-observations} uses the large budget of
Table~\ref{tab:numerical-budgets}, with 65,536 evaluation pairs, and builds the
vector and mean inputs from the same draws. For the vector input, the kernel
conditional and the marginal use the product of the replicate likelihoods, and
the BA mixture has diagonal component covariances. A second version of BA uses
full covariances. The posterior estimator is not run for this case.

\subsection{Mean-and-variance settings and checks}
\label{sec:mean-variance-error-controls}

The KL discrepancy between two Gaussians has a closed form, and the area and
Kolmogorov discrepancies are computed from their quantile and distribution
functions. The exact KL objective is computed by quadrature
(Section~\ref{sec:mean-variance-experiment}). The area and Kolmogorov EIGs are
computed by Monte Carlo integration with a binned density estimate. We average
two runs of $2\times10^7$ prior samples each, which agree to within
$3\times10^{-4}$ nats. The same procedure reproduces the KL EIGs from
quadrature to within $3\times10^{-4}$ nats. The fits
in Figure~\ref{fig:mean-variance-objectives} use the exact learning marginal
$\Normal(0,1.09)$.

The forward-simulation RMSEs in Table~\ref{tab:estimator-accuracy} change
little with the training size, because much of their error comes from the
finite evaluation sample. With the largest fits held fixed and the exact learning
marginal in place of the Sobol marginal, increasing the evaluation pairs from
16,384 to 131,072 lowers both RMSEs to at most $0.0032$ nats. For the posterior estimator, the diagnostics flag all 864 MCMC outcomes at
the small budget and 1,721 of 1,728 at the medium budget. The learning model of
this example is linear in the parameters, with Gaussian prior and noise, so the
posterior is Gaussian. At three angles, we therefore also replace MCMC with
independent draws from this exact posterior, for the same learning outcomes, so
that the remaining error comes from the KDE and the outer average.

\subsubsection{Reference-grid settings}
\label{sec:reference-grid-controls}

For a Gaussian reference with mean $\mu_{\mathrm{ref}}$ and standard deviation
$\sigma_{\mathrm{ref}}$, the KL discrepancy of the
predicted distribution~\eqref{eq:mean-variance-candidate} is
\begin{equation}
 z(\param;\pref)
 =\frac12\left[\param_2-\log\sigma_{\mathrm{ref}}^2
 +\exp(-\param_2)\{\sigma_{\mathrm{ref}}^2
                   +(\param_1-\mu_{\mathrm{ref}})^2\}-1\right].
 \label{eq:mean-variance-reference-grid-score}
\end{equation}
With the prior covariance $\operatorname{diag}(1.21,1)$, the parameter and
predictive EIGs both equal
$\tfrac12\log[1+(1.21\cos^2\design+\sin^2\design)/0.3^2]$, which has its only
maximum at $\design=0$.

\begin{figure}[tbh]
\centering
\includegraphics[width=0.95\linewidth]{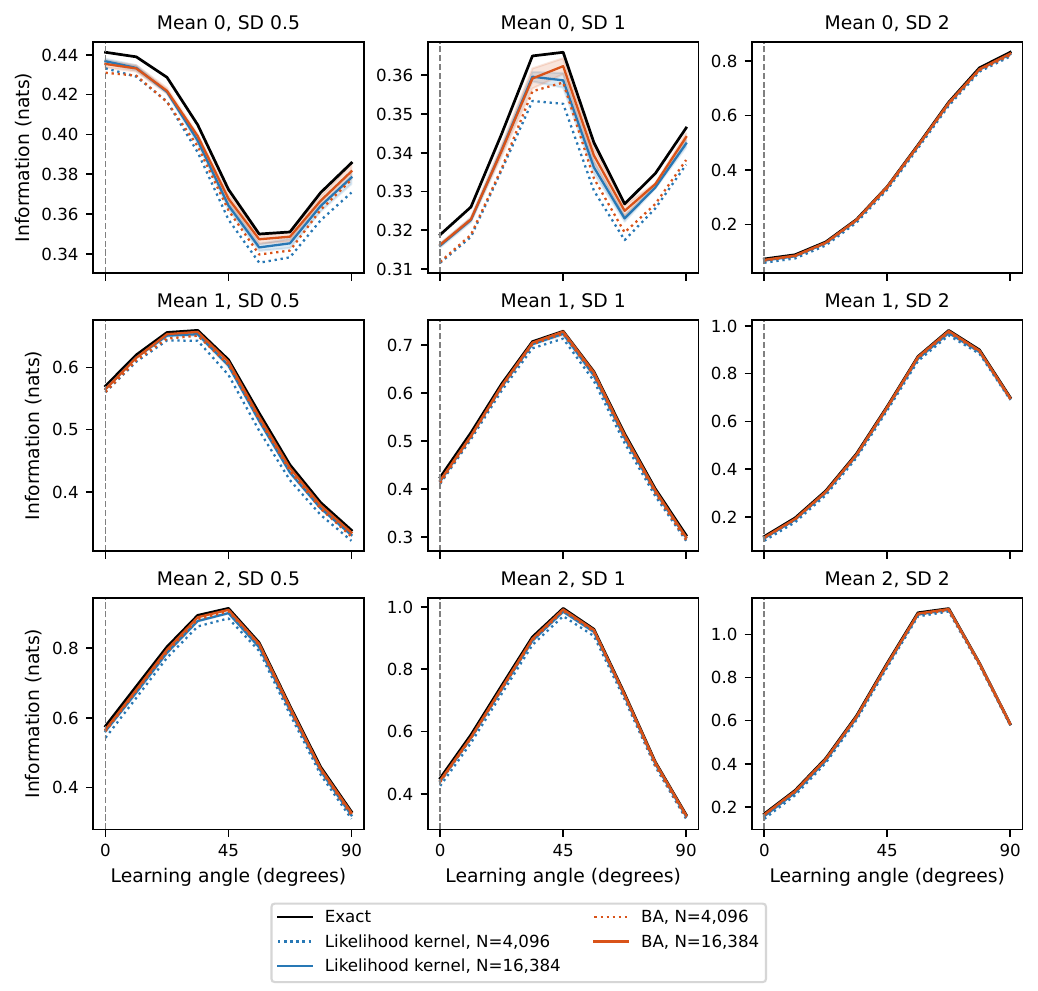}
\caption{Estimated and exact utilities for the reference grid. Each panel fixes
one Gaussian validation reference. Dotted and solid curves use 4,096 and 16,384
training pairs and average three independent repetitions. Shading spans one standard error across repetitions at the larger size. Black curves give the
exact utilities from quadrature.}
\label{fig:reference-grid-estimators}
\end{figure}

The forward-simulation estimators use 4,096 or 16,384 training pairs and the
exact learning marginal, in three repetitions.
Figure~\ref{fig:reference-grid-estimators} compares their utilities with the
exact ones from quadrature for all nine references. For the reference
with mean zero and standard deviation one, the two best candidates differ by
only $0.000946$ nats.

\subsection{Thermal model and exact calculations}
\label{sec:thermal-model-controls}

\paragraph{Candidates}
At the prior means of $k$ and~$c_{\mathrm v}$, the nominal cooling times
$\tau_0(L)$ equal $9.36$, $65.74$, and $357.64\,\mathrm s$ for $L=2$, $10$, and
$50\,\mathrm{mm}$.

\paragraph{Exact EIG}
At fixed~$k$, the validation response~\eqref{validation_model_thermal}
decreases strictly in~$c_{\mathrm v}$. A change of variables from
$(k,c_{\mathrm v})$ to $(k,F)$ therefore gives the prior density of~$F$ on a
grid. Because the learning noise is additive and Gaussian, all densities of~$Y$
needed for the EIGs then follow by one-dimensional integration. Refining the
grids changes no EIG in the fourth decimal place. The posterior regions and
densities in Figure~\ref{fig:thermal-mechanism} use the same construction on
coarser grids. For
Version~II, we evaluate the fixed-reference EIG for reference means from 540 to
$1160\,{}^\circ\mathrm C$ in steps of $10\,{}^\circ\mathrm C$, which covers
$99.98\%$ of their distribution.

\subsubsection{Fixed and shifted references}
\label{sec:thermal-fixed-reference-controls}

In the shifted-reference comparison, with 65,536 training pairs and three
repetitions, the kernel-mixture RMSEs against the exact EIG are at most
$0.0050$ nats for every reference and for the predictive target, and each
target selects its exact optimum in every repetition. The estimated gains of
the validation optimum over the parameter optimum are $0.2414\pm0.0018$,
$0.2778\pm0.0019$, and $0.3242\pm0.0018$ nats for shifts of 0, 20, and
$50\,{}^\circ\mathrm C$, against the exact $0.2425$, $0.2777$, and $0.3232$
nats (standard errors across repetitions).

\subsubsection{Prospective validation settings and checks}
\label{sec:thermal-prospective-refinements}

Each repetition uses 64 reference scenarios that share one set of learning
simulations, with 16,384 training pairs at every design. We use the kernel
mixture~\eqref{eq:conditional-marginal-mixture}. At the parameter optimum, the
nominal design, and the validation optimum, we also refit with 4,096 and 65,536
training pairs. At the validation optimum, increasing the training pairs from
4,096 to 65,536 moves the estimate from
$0.354$ to $0.366$ nats, against the exact $0.363$ nats, without changing the
ordering of these three designs. For four fixed reference means at these
designs, BA estimates exceed the kernel-mixture estimates by $0.0049$ nats on
average.

\subsection{Ten-parameter model and settings}
\label{sec:ten-dimensional-controls}

Under the prior, the parameters are independent Gaussians,
$\Theta_j\sim\Normal(m_j,s_j^2)$ for $j=1,\ldots,10$. Each component of the
learning design~$\design\in\RR^{10}$ varies between the bounds in
Table~\ref{tab:ten-dimensional-configuration}. The scalar learning observation
is $Y=G(\Param,\design)+\learnnoise$ with $\learnnoise\sim\Normal(0,0.1^2)$ and
\begin{equation}
\begin{split}
 G(\param,\design)={}&
 \param_1\design_1+\param_2\design_2^2+\param_3^2\design_3
 +\sin(\param_4\design_4)
 +\exp(c(0.15\param_5))\design_5\\
 &+\param_6\sqrt{|\design_6|+10^{-12}}
 +0.25\param_7\param_1\design_7
 +0.15\param_8^2\design_8^2
 +\cos(\param_9+\design_9)\\
 &+0.10\param_{10}\design_{10}^3
 +0.05\param_2\param_5\design_1\design_5
 -0.03\param_4\param_9\design_4\design_9
 +0.02\param_6\param_{10}\design_6\design_{10},
\end{split}
\label{observation_model_10D}
\end{equation}
where $c(a)=\min(50,\max(-50,a))$ bounds the argument of the exponential. The
predicted validation distribution is $\Normal(F(\param),0.1^2)$, where the
fixed validation conditions are built into
\begin{equation}
\begin{split}
 F(\param)={}&0.64\param_1+0.40\param_2^2+1.21\param_3
 +0.08\param_1\param_3+\sin(\param_4+0.60)
 +0.65\exp(c(0.10\param_5))\\
 &+0.15\param_6^2\sqrt{0.90}
 +0.0375\param_7\param_8+\cos(0.70\param_9)
 +0.096\param_{10}^3\\
 &+0.055\param_2\param_6-0.0168\param_4\param_9
 +0.02\param_5\param_7\param_{10}.
\end{split}
\label{validation_model_10D}
\end{equation}
The reference has mean $F(\param^{\mathrm{ref}})$ and standard deviation $0.1$,
with $\param^{\mathrm{ref}}$ given in
Table~\ref{tab:ten-dimensional-configuration}.

\begin{table}[tbh]
\centering
\caption{Settings of the ten-parameter example. The columns give the prior
means and standard deviations, the parameter used to construct the reference,
and the lower and upper bounds of the learning design. The displayed values are
rounded, and the calculations use full precision.}
\label{tab:ten-dimensional-configuration}
\begin{tabular}{rrrrrr}
\toprule
$j$ & $m_j$ & $s_j$ & $\param_j^{\mathrm{ref}}$ & $\design_{j,\min}$ & $\design_{j,\max}$\\
\midrule
1 & 1.288885 & 0.245303 & 1.658229 & 0.311908 & 2.444463\\
2 & 0.723341 & 0.145041 & 0.736847 & 0.322867 & 2.360994\\
3 & 2.518877 & 0.146304 & 2.441349 & 0.311999 & 1.862814\\
4 & 2.329322 & 0.093586 & 2.160297 & 0.486272 & 1.382841\\
5 & 2.522667 & 0.170243 & 2.113957 & 0.330142 & 2.225426\\
6 & 0.951516 & 0.081637 & 0.830632 & 0.269786 & 1.215955\\
7 & 0.599940 & 0.150301 & 0.759364 & 0.279455 & 0.818566\\
8 & 1.602624 & 0.143582 & 1.647879 & 0.193294 & 2.142364\\
9 & 1.127963 & 0.198613 & 0.978335 & 0.249674 & 1.024701\\
10 & 1.009953 & 0.299220 & 0.331121 & 0.433097 & 1.439232\\
\bottomrule
\end{tabular}
\end{table}

The initial kernel search over up to 512 neighbors selects its largest value,
so Section~\ref{sec:estimator-accuracy} repeats the tuning with up to 8,192
neighbors and all simulated samples unchanged. Averaged over the ten candidates and three repetitions, the kernel-mixture
estimate is then lower than BA by $0.0058\pm0.0002$ nats. The two fits that select 8,192
neighbors still do so when 16,384 and 32,768 are allowed. Every MCMC outcome in
this example is flagged. At two candidates, replacing MCMC with independent
posterior samples raises the square-root KDE estimates by $0.071$ and $0.090$
nats.

\section*{Acknowledgments}

This work was supported by the Center for Prediction, Reasoning, and
Intelligence for Multiphysics Exploration (C-PRIME), a PSAAP-IV project
funded by the U.S. Department of Energy under grant DE-NA0004264
(program manager: David Etim). CFK acknowledges support from
the National Science Foundation under grant DGE 1841052. XH
acknowledges support from the Department of the Navy under awards
N00014-23-1-2735 and N00014-25-1-2411, issued by the Office of Naval
Research, and from the U.S. Department of Energy, Office of Science,
Office of Advanced Scientific Computing Research (ASCR), under award
DE-SC0026902. The authors acknowledge computational resources and services
provided by Advanced Research Computing at the University of Michigan,
Ann Arbor.

The authors wrote the original code for the numerical experiments. Claude (Anthropic) and Codex (OpenAI) then helped improve, organize, and check this code, extend it to some additional estimators and test cases, and run the experiments.  All reported results and figures are produced by the final code. Claude and Codex also helped revise the wording and organization of the manuscript. The authors directed this work, tested the code, including against exact reference calculations where these are available, and checked all mathematical content and references themselves. The authors assume responsibility for all content.

\bibliographystyle{unsrtnat-initials}
\bibliography{bib}

\end{document}